\documentclass[aps,prd,10pt,twocolumn,superscriptaddress,nofootinbib,floatfix]{revtex4-2}

\usepackage{amsmath,amssymb,amsfonts,bm}
\usepackage{graphicx}
\usepackage{booktabs}
\usepackage{xcolor}
\usepackage[colorlinks=true,linkcolor=blue,citecolor=blue,urlcolor=blue]{hyperref}

\newcommand{\SU}{\mathrm{SU}}
\newcommand{\SE}{\mathrm{SE}}
\newcommand{\Tr}{\mathrm{Tr}}
\newcommand{\Dc}{D_c}

\begin{document}

\title{Self-Supervised Adaptive Multigrid Setup for 4D Lattice QCD\\
with Standard Transformer Architectures}

\author{B.~G.~Lasscock}
\email{blasscoc@sparkfusionlabs.com}
\affiliation{Spark Fusion Labs}

\date{\today}

\begin{abstract}
Building on recent machine-learning preconditioners for lattice QCD, we show that standard Transformer components trained self-supervised on inexpensive heavy-sea $32^4$ gauge configurations can accelerate exact single-right-hand-side four-dimensional Wilson-Dirac Hybrid Monte Carlo (HMC) on $32^4$--$64^4$ lattices.
Adaptive multigrid removes critical slowing down in Dirac inversions, but iteratively rebuilding its prolongator on every molecular-dynamics step carries high setup and memory overhead in single-right-hand-side HMC.
We train a deterministic neural surrogate solely for the two-level prolongator using a label-free near-null-space projection objective, while keeping fine-grid smoothing, exact Galerkin coarsening, and double-precision outer defect correction as exact numerical linear algebra integrated with unmodified upstream \texttt{QUDA}.
Isolating exact local $\SU(3)$ gauge equivariance at the block boundary via spanning-tree parallel transport allows standard Transformer layers to execute directly on the coarse lattice without custom fine-grid equivariant kernels.
Evaluated zero-shot at lighter quark masses and up to $16\times$ larger volumes on a single NVIDIA DGX Spark workstation, amortized setup cuts $48^4$ multigrid setup time by $75\times$--$91\times$ relative to the \texttt{QUDA} multigrid baseline and enables 8-bit and 4-bit V-cycles inside exact double-precision refinement.
In light-quark single-right-hand-side inversions across $32^4$--$64^4$, exact double-precision normal-equation solves run $1.8\times$--$2.2\times$ faster than half-precision \texttt{QUDA} conjugate gradient ($2.2\times$--$3.6\times$ faster than single-precision conjugate gradient, including $3.1\times$ on a tiled near-critical $64^4$ background where half-precision conjugate gradient stalls), while matched single-precision direct solves run $1.7\times$--$2.6\times$ faster than \texttt{QUDA} BiCGStab ($23\times$--$29\times$ faster than single-right-hand-side \texttt{QUDA} multigrid).
The same $32^4$-trained weights sustain concurrent two-chain $48^4$ dynamical HMC and live single-GPU $64^4$ Hasenbusch HMC ($1.25\times$ faster than \texttt{QUDA} conjugate gradient even on early-thermalization backgrounds) where classical multigrid exceeds memory.
We also identify where unpreconditioned solvers remain competitive at heavy quark mass or early thermalization and where 8-bit V-cycles outperform 4-bit arithmetic in single-pass direct solves near the chiral limit.
\end{abstract}

\maketitle

\section{Introduction}
\label{sec:intro}

Numerical simulations of four-dimensional lattice quantum chromodynamics (LQCD)~\cite{wilson1974} spend most of their wall-clock time inverting large, sparse, ill-conditioned lattice Dirac operators,
\begin{equation}
\bigl(D^\dagger D\bigr)[U,\kappa]\, x = \phi,
\label{eq:dirac_normal}
\end{equation}
during Hybrid Monte Carlo (HMC)~\cite{duane1987} gauge generation and hadronic correlation-function measurements.
For the Wilson-Dirac operator~\cite{wilson1974}, the largest singular value is $O(1)$ in lattice units while the lowest singular values crowd near zero as the bare quark mass decreases ($\kappa \to \kappa_c$) and the lattice spacing shrinks ($a \to 0$).
Consequently, the condition number scales as $\kappa_{\mathrm{cond}}(D) \propto (a m_q)^{-1}$ and that of the normal operator as $\kappa_{\mathrm{cond}}(D^\dagger D) \propto (a m_q)^{-2}$~\cite{gattringer2010}.
Even with even-odd preconditioning~\cite{degrand1990}, standard Krylov solvers such as even-odd Conjugate Gradient (\texttt{EO-CG}) or BiCGStab require iteration counts scaling as $\sqrt{\kappa_{\mathrm{cond}}(D^\dagger D)} \propto (a m_q)^{-1}$ and suffer critical slowing down near the chiral limit~\cite{luscher2007,frommer2014}.

Efforts to accelerate GPU Dirac inversions toward the chiral limit address two distinct factors: the memory traffic per matrix-vector product and the total number of solver iterations.
On the memory-traffic side, Clark, Babich, Barros, Brower, and Rebbi~\cite{clark2010} showed that four-dimensional Wilson-Dirac stencils perform roughly one floating-point operation per byte transferred, well below the GPU's compute-to-bandwidth ratio (the number of floating-point operations the chip can execute per byte fetched from off-chip memory), leaving arithmetic units waiting on memory transfers.
In their open-source GPU library \texttt{QUDA}~\cite{clark2010}, lowering stencil storage precision on a GTX 280 raised Wilson-Dirac throughput from $\sim 40\,\mathrm{GFLOP/s}$ (\texttt{FP64}) to $\sim 135\,\mathrm{GFLOP/s}$ (\texttt{FP32}) and $\sim 212\,\mathrm{GFLOP/s}$ (16-bit fixed-point ``half'' with a per-site \texttt{FP32} scale), allowing reliable-update \texttt{FP64}/16-bit Krylov solvers to sustain over $100\,\mathrm{GFLOP/s}$ at double-precision accuracy (though half-precision iteration counts still grow at light quark masses~\cite{clark2010}).
Subsequent \texttt{QUDA} developments extended mixed-precision storage to 8-bit fixed-point (``quarter'') preconditioning~\cite{tu2021} and custom 20-bit/30-bit bit-packed shared-exponent fixed-point formats to increase precision at fixed memory traffic~\cite{clark2023bang}, and harnessed Tensor Cores on the dense fifth-dimension operator of M\"obius domain-wall fermions inside a multi-splitting reduced-$L_s$ preconditioner, achieving $31\%$--$51\%$ strong-scaling speedups over standard CG on multi-node GPU clusters~\cite{tu2021}.
On the iteration-count side, L\"uscher demonstrated the local coherence of infrared (IR) near-null quark modes in four-dimensional QCD~\cite{luscher2007}, while Brannick \textit{et al.}~\cite{brannick2008} introduced adaptive smoothed-aggregation multigrid for the two-dimensional Schwinger normal operator $D^\dagger D$. Babich \textit{et al.}~\cite{babich2010} and Frommer \textit{et al.}~\cite{frommer2014} then formulated chirality-preserving adaptive algebraic multigrid (\texttt{AMG}) directly for the four-dimensional Wilson-Dirac operator $D$.
By constructing a chirality-preserving block prolongator $P$ built from locally coherent near-null-space vectors and an exact Galerkin coarse operator $\Dc = P^\dagger D P$, adaptive multigrid combines a coarse-grid IR correction (restricting the residual via $P^\dagger$, solving on the coarse grid with $\Dc$, and prolongating the correction back via $P$) with local fine-grid ultraviolet (UV) post-smoothing (typically $V(0,\nu)$ cycles without pre-smoothing), forming a multigrid V-cycle.
This multigrid cycle (and its multilevel extensions) keeps outer Krylov iteration counts at $O(10)$--$O(50)$ independent of quark mass, cuts solve-only floating-point cost by $3\times$--$15\times$ over CG on anisotropic $32^3 \times 96$ lattices toward the critical mass~\cite{babich2010}, achieves $22\times$--$29\times$ CPU solve speedups on large clover-improved lattices (such as $48^4$ and $64^4$)~\cite{frommer2014}, and delivers up to $10\times$ solve-only GPU speedups in fine-grained \texttt{QUDA} multigrid~\cite{clark2016}.

Since early GPU lattice solvers~\cite{clark2010}, the peak compute-to-bandwidth ratio of GPU hardware (from scalar \texttt{FP32} to dense 4-bit Tensor Cores) has grown by more than two orders of magnitude, rising from $6.6\,\mathrm{FLOP/byte}$ on the GTX 280 used in Ref.~\cite{clark2010} ($933\,\mathrm{GFLOP/s}$ \texttt{FP32} at $141.7\,\mathrm{GB/s}$) to $1{,}830\,\mathrm{FLOP/byte}$ in dense 4-bit precision on the $128\,\mathrm{GB}$ \texttt{GB10} DGX Spark ($500\,\mathrm{TFLOP/s}$ dense \texttt{NVFP4} at $273\,\mathrm{GB/s}$ unified memory~\cite{nvidia_gb10_2025}).
Like datacenter Blackwell systems (\texttt{B200}/\texttt{GB200})~\cite{nvidia_blackwell2024}, the \texttt{GB10} incorporates fifth-generation Tensor Cores with native \texttt{FP8} and \texttt{NVFP4}, a hardware-supported 4-bit floating-point format~\cite{nvidia_blackwell2024,nvidia_nvfp4_2025} that extends native hardware precision beyond the 16-bit and 8-bit fixed-point formats explored in earlier LQCD solver studies~\cite{clark2010,tu2021} (and complementary 20-bit/30-bit shared-exponent formats~\cite{clark2023bang}; details of the 4-bit format and Blackwell roofline are summarized in Appendix~\ref{app:blackwell}).
This hardware evolution reflects a broader trend in modern deep-learning workloads toward dense low-precision Tensor Core matrix multiplications, SRAM-tiled FlashAttention~\cite{dao2022flash}, and sub-8-bit compression~\cite{rouhani2023mx} to maximize throughput under tight memory bandwidth.

Dynamical HMC poses two coupled bottlenecks because each molecular-dynamics step requires solving Eq.~\eqref{eq:dirac_normal} for a single pseudofermion right-hand side $\phi$ ($1$-RHS) on an evolving gauge field $U$.
Near the chiral limit, $\kappa_{\mathrm{cond}}(D^\dagger D) \propto (a m_q)^{-2}$ grows large and low-precision mantissas run out of resolution relative to the spectral spread.
As established in prior mixed-precision LQCD studies~\cite{clark2010,clark2023bang}, round-off error in unpreconditioned Krylov solvers then degrades orthogonality and causes stagnation or breakdown.
Adaptive multigrid avoids this barrier by keeping outer Krylov iteration counts at $O(10)$--$O(50)$ independent of quark mass~\cite{babich2010,frommer2014}, allowing \texttt{QUDA-MG} to execute fine-level smoothing in 16-bit fixed-point precision inside mixed-precision cycles~\cite{clark2016} and enabling 8-bit fixed-point storage in \texttt{QUDA} preconditioners~\cite{tu2021}.
Blackwell's native \texttt{FP8} and 4-bit \texttt{FP4} (\texttt{E2M1}) formats~\cite{nvidia_blackwell2024,nvidia_nvfp4_2025} make it natural to test whether multigrid conditioning lets V-cycles extend down to 4 bits.

In hadron spectroscopy and other measurement workflows, classical \texttt{QUDA-MG} explicitly amortizes its setup cost across $O(10^5)$--$O(10^6)$ solves on a fixed gauge configuration~\cite{clark2016}, and batching multiple right-hand sides further increases data reuse~\cite{clark2016}.
In live $1$-RHS HMC gauge generation, however, $U_\mu(x)$ evolves along the molecular-dynamics trajectory so setup overhead can no longer be amortized across many right-hand sides~\cite{tu2021}.
Production codes avoid rebuilding $P$ from scratch at every step by applying periodic subspace updates (such as \texttt{updateMultigridQuda} in \texttt{QUDA} or lightweight refreshes in \texttt{DD-$\alpha$AMG}~\cite{bacchio2016}).
Nevertheless, iterative subspace construction and updates remain memory-bandwidth bound and retaining a persistent multilevel hierarchy incurs a large memory footprint on large four-dimensional volumes (Sec.~\ref{sec:blackwell}), while history-dependent updates require tight solver tolerances to preserve HMC reversibility~\cite{bacchio2016}.
Offloading prolongator ($P$) construction onto Blackwell's Tensor Cores via a deterministic, stateless neural surrogate $P_\theta(U)$ offers a direct path to retain multigrid convergence and sub-8-bit V-cycle bandwidth compression in live $1$-RHS HMC without persistent iterative setup overhead.

Recent work has explored machine learning to amortize Dirac preconditioner construction across gauge configurations without biasing physics observables.
Sun \textit{et al.}~\cite{sun2026} introduced a zero-label operator-learning framework in the two-dimensional $U(1)$ Schwinger model that maps the gauge field $U$ to an effective field $\tilde{U}$, defining a sparse preconditioner $\Gamma = D^\dagger D[\tilde{U}]$ (and powers $\Gamma^p$) inside preconditioned CG with zero-shot volume transfer.
Because that local sparse preconditioner lacks a coarse-grid hierarchy, it reduces CG iterations without deflating long-wavelength infrared modes.
For four-dimensional $\SU(3)$ lattice QCD, Lehner and Wettig~\cite{lehner2024} formulated gauge-equivariant multigrid pooling and unpooling layers trained per configuration on $8^3 \times 16$ lattices, while Pfahler, Kn\"uttel, Lehner, and Wettig~\cite{pfahler2026} built on lattice gauge-equivariant convolutional networks~\cite{favoni2022} to develop a parallel-transport and spin-linear (\texttt{PT}+\texttt{L}) GENN preconditioner (without pooling) that trains without exact inverses and transfers without retraining to unseen quenched gauge configurations.
Nagai, Ohno, and Tomiya~\cite{nagai2025cask} introduced \textsc{CASK}, a gauge-covariant Transformer layer based on Frobenius inner products of links and extended staples for self-learning HMC.
Because these exact gauge-equivariant lattice architectures rely on custom parallel-transport convolutions or staple-inner-product attention at every layer~\cite{favoni2022,lehner2024,pfahler2026,nagai2025cask}, they cannot directly run the unmodified dense low-precision Tensor Core matrix multiplications and FlashAttention kernels~\cite{dao2022flash} widely used in modern deep learning.
To preserve exact local $\SU(3)$ gauge equivariance without giving up those GPU primitives, we isolate all gauge-covariant operations at the $O(N)$ $4^4$-block tokenizer and de-tokenizer boundary via local maximal-tree parallel transport (\textsc{Gauge-RICE}), leaving the Transformer backbone to operate strictly on gauge-invariant coarse-block scalars while exact analytic Galerkin coarsening ($\Dc = P^\dagger D P$) handles all inter-block color transport.

In this paper, we formulate and evaluate this boundary-canonicalized architecture inside \texttt{QUDA} and Babich's adaptive multigrid solver to make Blackwell hardware work efficiently for exact 4D LQCD.
Following the label-free training paradigm shared by recent neural lattice-gauge-theory preconditioners~\cite{sun2026,pfahler2026} and physical-coordinate scientific representation learning~\cite{gajula2026,lasscock2026image}, we train strictly self-supervised without computing labeled quark propagators $D^{-1}b$.
Our model minimizes a local near-null-space projection objective on cheap smoothed test vectors from $32^4$ gauge configurations before zero-shot deployment on $48^4$ and $64^4$ lattices.
Specifically, we offload only the multigrid prolongator setup ($P$) onto Blackwell's Tensor Cores via a deterministic Isotropic 4D Axial Vision Transformer, keeping fine smoothing, exact Galerkin coarsening ($\Dc = P^\dagger D P$), and outer \texttt{FP64} defect correction as exact numerical linear algebra, with outer \texttt{FP64} residuals, fermion forces, and Metropolis evaluation handled by unmodified upstream \texttt{QUDA}.
We pair our $O(N)$ local $\SU(3)$ parallel-transport boundary (\textsc{Gauge-RICE}) with four-dimensional toroidal physical-scale rotary position embeddings (RoPE) adapted from subsurface geophysics~\cite{gajula2026,lasscock2026image}, an isotropic 4D axial backbone~\cite{ho2019axial,li2023factformer}, and a Feature-wise Linear Modulation (\texttt{FiLM}) fine-site decoder~\cite{perez2018film}.
A parameter-matched vanilla stock ViT ablation isolates the contribution of the two physics bridges from the axial backbone and \texttt{FiLM} decoder.
On a single $128\,\mathrm{GB}$ Blackwell \texttt{GB10} GPU, Tensor-Core prolongator setup accelerates thermalized $48^4$ multigrid setup by $75\times$--$91\times$ over classical \texttt{QUDA-MG} ($1.99\,\mathrm{s}$ vs.\ $149.8$--$180.4\,\mathrm{s}$) and enables $3.2\times$-compressed \texttt{FP8} and hardware 4-bit \texttt{FP4} (\texttt{E2M1}) V-cycles inside an exact \texttt{FP64} defect-correction solver that converges to exact \texttt{FP64} residual tolerances.
Across $32^4$, $48^4$, and $64^4$ lattices, we map the convergence and throughput trade-off between 4-bit and \texttt{FP8} V-cycles down to near-physical valence quark mass, demonstrate zero-shot $48^4$ dynamical HMC relaxation and exact quark-propagator parity (with host spectroscopy validated on a $32^4$ \texttt{QUDA} reference ensemble against published SESAM~\cite{eicker1999} and T$\chi$L~\cite{orth2005} benchmarks), and demonstrate a live single-GPU $64^4$ near-critical ($\kappa=0.1602$) Hasenbusch HMC stress test where classical \texttt{QUDA-MG} exhausts memory.

Section~\ref{sec:mg} reviews two-level chirality-split adaptive multigrid and our self-supervised near-null-space objective.
Section~\ref{sec:arch} describes \textsc{Gauge-RICE} tokenization, four-dimensional physical-scale periodic RoPE, and our Isotropic 4D Axial ViT architecture.
Section~\ref{sec:blackwell} details our reference Blackwell GB10 architecture (and its accelerator commonality with datacenter Blackwell systems), our \texttt{QUDA} baseline and integration boundary, our mixed-precision V-cycle, exact \texttt{FP64} defect correction, and unified-memory co-design.
Section~\ref{sec:results} presents exact physics verification gates, the domain-shift and reduced-precision benchmarks across $32^4$--$64^4$ lattices, live $48^4$ two-chain thermalization, and live $64^4$ Hasenbusch HMC.
Section~\ref{sec:discussion} summarizes our conclusions and outlines scope boundaries and future directions, with implementation hyperparameters in Appendix~\ref{app:impl}, Blackwell/\texttt{NVFP4} hardware details in Appendix~\ref{app:blackwell}, and the physics-gated optimization ledger (\texttt{EXP01}--\texttt{EXP22}) in Appendix~\ref{app:autoresearch}.

\section{Adaptive Multigrid Formulation and Self-Supervised Setup}
\label{sec:mg}

\subsection{Wilson-Dirac Operator and Chirality-Split Galerkin Multigrid}

To isolate solver, preconditioning, and mixed-precision behavior without the additional tuning variable of $O(a)$ improvement ($c_{\mathrm{SW}}$), we study two degenerate flavors ($N_f = 2$) of unimproved Wilson fermions coupled to the standard Wilson plaquette gauge action at $\beta = 5.60$ on a four-dimensional hypercubic torus $\Lambda = \mathbb{Z}_L^4$ with periodic boundary conditions.
This canonical action retains full four-dimensional $\SU(3)$ gauge symmetry and chiral critical slowing down while providing established hadron-spectrum baselines from the SESAM~\cite{eicker1999} and T$\chi$L~\cite{orth2005} collaborations. Incorporating improved clover terms and $N_f = 2+1$ ensembles is left to future work.
Because lighter dynamical sea quarks shift the effective gauge coupling upward, the unimproved $N_f = 2$ action at $\beta = 5.60$ has two distinct chiral limits that we keep strictly separate throughout this study. The valence critical coupling on heavy-sea ($\kappa_{\mathrm{sea}} = 0.1560$) gauge backgrounds lies at $\kappa_c^{\mathrm{val}} \approx 0.16035$, whereas the full dynamical chiral limit lies lower at $\kappa_c^{\mathrm{dyn}} = 0.158507^{+41}_{-44} \approx 0.15851$~\cite{eicker1999}.
Self-supervised training and $32^4$ partially quenched solver benchmarks use dynamical $\kappa_{\mathrm{sea}} = 0.1560$ backgrounds ($m_\pi \approx 900\,\mathrm{MeV}$, $\langle P \rangle = 0.5698$), sweeping $\kappa_{\mathrm{val}} \in [0.1560, 0.1602]$ to test Dirac conditioning down to near-physical valence pion masses.
Standalone $48^4$ benchmarks use a thermalized $48^4$ dynamical configuration ($\kappa_{\mathrm{sea}} = 0.1580$, $\langle P \rangle = 0.5729$) evaluated at unitary $\kappa = 0.1580$ and near-critical $\kappa = 0.1583$.
At $64^4$, we evaluate both a dynamical early-thermalization configuration ($\langle P \rangle = 0.5495$, $\kappa = 0.1602$) and an explicitly tagged periodically replicated $2^4$ copy of a held-out $32^4$ configuration (\texttt{tiled\_32}, $\langle P \rangle = 0.5698$, $\kappa \in \{0.1601, 0.1602\}$) to isolate equilibrated-plaquette near-critical systems scaling (noting that periodic replication repeats wavelengths $\lambda \le 32$ without introducing genuine $\lambda \in (32, 64]$ modes, whereas all other lattices and all live $48^4$ and $64^4$ HMC runs are native dynamical configurations).
Unitary dynamical $48^4$ HMC thermalization and hadron spectroscopy operate at the canonical T$\chi$L benchmark point $\kappa_{\mathrm{sea}} = \kappa_{\mathrm{val}} = 0.1580$ ($m_\pi = 0.4896(94)\,\mathrm{GeV} \approx 490\,\mathrm{MeV}$ using $r_0 = 0.5\,\mathrm{fm}$, $m_\pi/m_\rho = 0.566(17) \approx 0.57$~\cite{orth2005}), roughly half the pion mass of the training ensemble ($m_\pi \approx 900\,\mathrm{MeV}$), simultaneously testing zero-shot transfer in volume ($32^4 \to 48^4$) and sea quark mass ($\kappa_{\mathrm{sea}} = 0.1560 \to 0.1580$).
Finally, a short-trajectory live $64^4$ Hasenbusch HMC run at $\kappa = 0.1602$ ($\kappa_{\mathrm{hb}} = 0.1580$) on early-thermalization ($\langle P \rangle = 0.541 \to 0.550$) backgrounds serves specifically as a single-GPU unified-memory and near-critical solver stress test at $16\times$ training volume, rather than an equilibrated $\beta = 5.60$ ensemble above $\kappa_c^{\mathrm{dyn}}$.
For a gauge configuration $U = \{U_\mu(x) \in \SU(3)\}_{x\in\Lambda,\mu\in\{0,1,2,3\}}$, the Wilson-Dirac operator acts on a quark spinor field $\psi(x) \in \mathbb{C}^{12}$ (three colors $\times$ four Dirac spins) as
\begin{equation}
\begin{aligned}
\bigl(D[U]\psi\bigr)(x) &= \psi(x) - \kappa \sum_{\mu=0}^{3} \Bigl[(1 - \gamma_\mu) U_\mu(x)\psi(x+\hat\mu) \\
&\quad + (1 + \gamma_\mu) U_\mu^\dagger(x-\hat\mu)\psi(x-\hat\mu) \Bigr],
\end{aligned}
\label{eq:wilson_dirac}
\end{equation}
where $\kappa = (2 m_0 + 8)^{-1}$ is the hopping parameter and $D[U]$ satisfies $\gamma_5$-Hermiticity, $\gamma_5 D[U] \gamma_5 = D^\dagger[U]$.
Under an arbitrary site-dependent local gauge transformation $\Omega(x) \in \SU(3)$, links and spinors transform as
\begin{equation}
U_\mu(x) \mapsto \Omega(x)\, U_\mu(x)\, \Omega^\dagger(x+\hat\mu), \qquad
\psi(x) \mapsto \Omega(x)\, \psi(x),
\label{eq:gauge_transform}
\end{equation}
so the Dirac operator transforms covariantly as $D[U^\Omega] = \Omega\, D[U]\, \Omega^\dagger$.

Following Babich \textit{et al.}~\cite{babich2010}, we partition $\Lambda$ into non-overlapping $4^4$ spacetime aggregation blocks ($256$ fine sites per coarse site), forming a coarse torus $\Lambda_c = \mathbb{Z}_{L_b}^4$ with $L_b = L/4$ ($L_b = 4, 8, 12, 16$ for $L = 16, 32, 48, 64$).
On each coarse block $b \in \Lambda_c$, a chirality-split prolongator $P$ maps a $12$-component coarse vector $e_c(b) \in \mathbb{C}^{12}$ ($N_c = 12$: $6$ degrees of freedom per chiral sector $\chi \in \{+,-\}$) onto the fine quark spinors supported at the $256$ fine sites $x \in b$ via a block-diagonal $12 \times 12$ matrix $P_x$ per site:
\begin{equation}
\bigl(P e_c\bigr)(x) = P_x\, e_c(b), \qquad
P_x = \begin{pmatrix} P_x^{(+)} & 0 \\ 0 & P_x^{(-)} \end{pmatrix},
\label{eq:prolongator_master}
\end{equation}
where each chiral block $P_x^{(\chi)} \in \mathbb{C}^{6\times 6}$ maps the $6$ coarse modes of chirality $\chi$ onto the $2\text{ spin}\times 3\text{ color}$ fine spinor components projected by $\Pi_\pm = \frac{1}{2}(1 \pm \gamma_5)$.
This block structure guarantees $\gamma_5 P = P \gamma_{5,c}$ with $\gamma_{5,c} = \mathrm{diag}(+I_6, -I_6)$ on each coarse site, preserving exact $\gamma_5$-Hermiticity on the coarse grid.
Block-orthonormalizing the columns within each chiral sector enforces
\begin{equation}
\sum_{x\in b} P_x^{(\chi)\dagger} P_x^{(\chi)} = I_6 \quad \Longleftrightarrow \quad P^\dagger P = I_{12|\Lambda_c|},
\label{eq:prolongator_ortho}
\end{equation}
so the restriction operator is $R = P^\dagger$ and the exact Galerkin coarse Dirac operator is
\begin{equation}
\Dc = P^\dagger D[U] P.
\label{eq:galerkin}
\end{equation}
Each two-level $V(0,\nu_{\mathrm{post}})$ cycle combines an inner solve of the $256\times$-smaller coarse system $\Dc e_c = P^\dagger r$ (which removes slow IR error modes inside $\mathrm{span}(P)$) with fine-grid post-smoothing using red-black successive over-relaxation (\texttt{RB-SOR}, which damps UV error modes locally).
The entire V-cycle is exact numerical linear algebra. The neural network's sole role is to generate $P[U]$ in one amortized forward pass rather than through iterative per-configuration setup.

\subsection{Self-Supervised Zero-Label Near-Null-Space Objective}

In four-dimensional adaptive multigrid~\cite{babich2010,frommer2014}, $P$ accelerates convergence when its local block columns span the low-lying near-null modes of $D[U]$, a property enabled in QCD by the local coherence of IR eigenmodes across $4^4$ blocks~\cite{luscher2007}.
To avoid generating expensive labeled quark propagators $D^{-1} b$ (and overfitting to specific source positions), we train strictly self-supervised on a near-null-space projection loss.

Following inexact inverse iteration~\cite{luscher2007} and adaptive-multigrid test-vector construction~\cite{brannick2008,babich2010,frommer2014}, on each training step we generate $K = 6$ approximate IR test vectors $\{v_{\mathrm{IR}}^{(a)}\}_{a=1}^{K}$ on the fly directly from $D[U]$ (without running classical multigrid setup) by applying two passes of $32$-iteration BiCGStab inverse iteration ($v_{\mathrm{IR}}^{(a)} \approx D[U]^{-2}\eta^{(a)}$) to random complex Gaussian spinors $\eta^{(a)}$, typically yielding $\|D[U] v_{\mathrm{IR}}^{(a)}\| / \|v_{\mathrm{IR}}^{(a)}\| \lesssim 0.04$ near the chiral limit.
Given the network's block-orthonormal prolongator $P_\theta[U]$, we minimize the exact orthogonal-complement projection residual
\begin{equation}
\mathcal{L}(\theta; U) = \frac{1}{K} \sum_{a=1}^{K}
\frac{\bigl\|\bigl(I - P_\theta[U]\, P_\theta^\dagger[U]\bigr)\, v_{\mathrm{IR}}^{(a)}\bigr\|_2^2}{\bigl\|v_{\mathrm{IR}}^{(a)}\bigr\|_2^2}.
\label{eq:ir_loss}
\end{equation}
Equation~\eqref{eq:ir_loss} directly maximizes the subspace overlap between $\mathrm{span}(P_\theta[U])$ and the infrared spectrum of $D[U]$, is invariant under unitary basis rotations within each coarse block, and is strictly gauge-invariant whenever $P_\theta[U^\Omega] = \Omega\, P_\theta[U]\, \Omega_c^\dagger$ for a block-diagonal coarse unitary $\Omega_c$ (Sec.~\ref{sec:arch}).

All models in this study (both our Isotropic 4D Axial ViT and the parameter-matched stock ViT ablation) are trained exclusively on $318$ dynamical $32^4$ gauge configurations ($\beta = 5.60, \kappa_{\mathrm{sea}} = 0.1560$, drawn from two independent HMC chains while holding two separate chains out for evaluation) using random hypercubic $16^4$ ($75\%$) and $24^4$ ($25\%$) crops across $\kappa_{\mathrm{val}} \in [0.1560, 0.1602]$ for $1{,}500$ AdamW steps ($\approx 57\,\mathrm{min}$ on one GB10 GPU).
No $48^4$ or $64^4$ configurations appear during training, so all $48^4$ and $64^4$ results in Sec.~\ref{sec:results} are strict zero-shot volume transfer.

\section{Gauge-Equivariant Isotropic 4D Axial ViT Architecture}
\label{sec:arch}

\subsection{Boundary Canonicalization vs.\ Per-Layer Gauge Equivariance}

Standard vision or video patchification cannot be applied directly to $U_\mu(x)$.
In images and video, pixels inside a patch share a single global RGB coordinate frame, so linear patch projection or averaging is well defined.
In lattice QCD, every site $x \in \Lambda$ carries an independent local $\SU(3)$ color basis (or color frame) subject to arbitrary local rotations $\Omega(x)$ [Eq.~\eqref{eq:gauge_transform}].
Averaging or linearly combining links across sites in a $4^4$ patch mixes incompatible local color frames and breaks gauge equivariance (quantified in Sec.~\ref{sec:results}).
Existing gauge-equivariant lattice networks (lattice gauge-equivariant CNNs~\cite{favoni2022}, parallel-transport convolutional networks for 2D pseudofermion normalizing flows~\cite{abbott2022}, GENN preconditioners~\cite{lehner2024,pfahler2026}, and staple-based covariant attention \textsc{CASK}~\cite{nagai2025cask}) enforce symmetry by building custom parallel-transport or Wilson-staple kernels into every layer.
While mathematically exact and broadly applicable to general gauge-covariant operators, custom per-layer group kernels cannot run unmodified FlashAttention and dense Vision Transformer GEMMs out of the box.

A related systems constraint appears in camera-conditioned view synthesis, where World Labs' \textsc{Atlas}~\cite{atlas2026} enforces exact global $\SE(3)$ camera-pose invariance inside attention via \textsc{RICE} (\textit{Rigid Invariant Camera Encoding}).
There, $O(N)$ per-token ray-frame transforms are applied to a 20-channel slice of attention queries and keys so that inner products depend only on pairwise relative poses, letting fused FlashAttention run unmodified instead of $O(N^2)$ pairwise ray kernels.
That in-attention factorization relies on flat Euclidean geometry and a single global rigid transformation.
In four-dimensional lattice QCD, however, site-dependent local $\SU(3)$ transformations and non-Abelian curvature ($F_{\mu\nu} \neq 0$) prevent any path-independent global query-key factorization across distant blocks.
Keeping only the shared systems principle of placing $O(N)$ per-token frame operations outside the fused attention kernel (whence the shorthand \textsc{Gauge-RICE}), we isolate local $\SU(3)$ covariance strictly at the $4^4$-block input and output boundary via local maximal-tree parallel transport, run an unmodified deterministic 4D Transformer purely on gauge-invariant coarse-block scalars, and leave all exact inter-block color transport to the analytic Galerkin coarse operator $\Dc = P^\dagger D[U] P$.

\subsection{\textsc{Gauge-RICE}: $O(N)$ Parallel-Transport Local-Frame Tokenization}

\begin{figure}[t]
\centering
\includegraphics[width=\columnwidth]{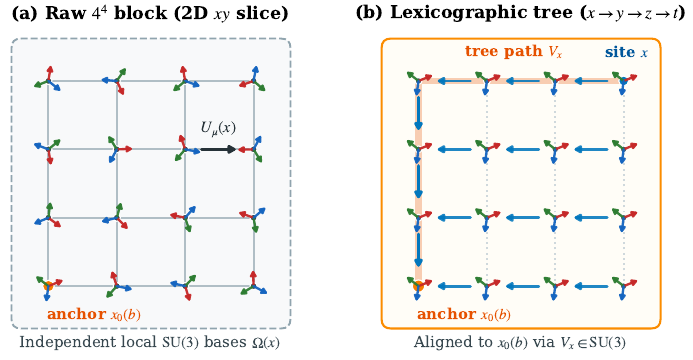}
\caption{\textsc{Gauge-RICE} spanning-tree parallel transport on a $4^4$ multigrid block (shown in a 2D $xy$ slice). (a) Raw lattice sites inside block $b$ carry independent local $\SU(3)$ color bases $\Omega(x)$ (colored triads), so naive patch averaging mixes incompatible frames. (b) Walking every site back to anchor corner $x_0(b)$ along the deterministic lexicographic spanning tree ($x \to y \to z \to t$) via \texttt{Polar-APE6} Wilson lines $V_x \in \SU(3)$ aligns all $256$ local color bases to $x_0(b)$ at one $3\times 3$ multiply per site ($O(N)$), while non-tree links (dotted) retain residual intra-block curvature.}
\label{fig:gauge_rice}
\end{figure}

\textsc{Gauge-RICE} enforces exact two-grid local $\SU(3)$ gauge equivariance strictly at the $O(N)$ $4^4$-block tokenizer and de-tokenizer boundary via local maximal-tree parallel transport.
Rather than choosing an arbitrary Vision Transformer patch size, we identify the Transformer's token grid directly with the adaptive multigrid coarse lattice $\Lambda_c$. Each $4^4$ aggregation block $b \in \Lambda_c$ becomes a single input token $z_b$, and the network outputs the prolongator columns supported on that block (Fig.~\ref{fig:gauge_rice}).
The boundary construction proceeds in four steps:

\smallskip
\noindent\textit{Step 1: Gauge-covariant UV filtering (\texttt{Polar-APE6}).} Starting from raw links $U_\mu(x)$, we apply $n = 6$ steps of four-dimensional isotropic APE smearing~\cite{albanese1987} ($\alpha = 0.55$, replacing the original 3D spatial staples and max-trace projection with 4D staples $S_\mu(x)$ via $U_\mu^{(k+1)} = \mathcal{P}_{\mathrm{polar}}[(1-\alpha) U_\mu^{(k)} + \frac{\alpha}{6} S_\mu^{(k)}]$ and bi-unitarily covariant polar projection onto $\SU(3)$ evaluated via $10$-step Newton-Schulz iteration and $\det^{-1/3}$ phase normalization), producing smoothed covariant links $U_\mu^{(6)}(x)$ that satisfy Eq.~\eqref{eq:gauge_transform}.

\smallskip
\noindent\textit{Step 2: Block spanning-tree local color frames $V_x \in \SU(3)$.} Inside each $4^4$ coarse block $b \in \Lambda_c$ with anchor corner $x_0(b) = (t_0, z_0, y_0, x_0)$, we define a deterministic loop-free spanning tree (local maximal-tree gauge fixing) by walking each fine site $x = x_0(b) + (\Delta t, \Delta z, \Delta y, \Delta x)$ back to $x_0(b)$ in lexicographic coordinate order (first along $x$, then $y$, then $z$, then $t$). Growing the tree outward in four sweeps ($t \to z \to y \to x$) computes all $255$ parallel-transport matrices $V_x \in \SU(3)$ as ordered products of \texttt{Polar-APE6} links using exactly one $3\times 3$ matrix multiply per site ($O(N)$ total). We construct $V_x$ from \texttt{Polar-APE6} links rather than raw links to damp short-distance UV fluctuations in the spanning-tree parallel transport, while still transporting the unsmeared links and raw plaquettes into the anchor frame in Step~3 so intra-block gauge curvature is preserved (the resulting path dependence is quantified in Sec.~\ref{sec:results}). Because the lexicographic coordinate ordering distinguishes axis directions inside each $4^4$ block, this spanning-tree choice breaks intra-block hypercubic $H(4)$ symmetry. Because the resulting prolongator serves strictly as an inner preconditioner wrapped by exact \texttt{FP64} outer defect correction, this introduces zero physical bias in converged forces or propagators (affecting only preconditioner iteration efficiency). Under Eq.~\eqref{eq:gauge_transform}, $V_x$ transforms as a two-point Wilson line:
\begin{equation}
V_x \mapsto \Omega\bigl(x_0(b)\bigr)\, V_x\, \Omega^\dagger(x).
\label{eq:vx_transform}
\end{equation}

\smallskip
\noindent\textit{Step 3: Anchor-frame transport and gauge-invariant patch tokenization.} Each of the $256$ fine sites $x \in b$ (with intra-block coordinates $\Delta_\mu \in \{0,1,2,3\}$) carries four outgoing raw links $U_\mu(x)$ ($\mu = 0,1,2,3$). To supply both raw and smoothed local connections together with local gauge curvature, we transport $14$ local $\SU(3)$ matrices per site ($256 \times 14$ across block $b$) into the anchor color frame at $x_0(b)$: the four raw links, four \texttt{Polar-APE6} links, and six raw elementary plaquettes $P_{\mu\nu}(x)$ ($\mu < \nu$),
\begin{align}
\widetilde{U}_\mu(x) &=
\begin{cases}
V_x\, U_\mu(x)\, V_{x+\hat\mu}^\dagger, & \Delta_\mu < 3, \\
V_x\, U_\mu^\dagger(x-\hat\mu)\, V_{x-\hat\mu}^\dagger, & \Delta_\mu = 3,
\end{cases}
\label{eq:transported_link}\\
\widetilde{P}_{\mu\nu}(x) &= V_x\, P_{\mu\nu}(x)\, V_x^\dagger,
\label{eq:transported_plaq}
\end{align}
with the same interior-link rule applied to $U_\mu^{(6)}(x)$ to form $\widetilde{U}_\mu^{(6)}(x)$. Using the backward interior link at $\Delta_\mu = 3$ keeps both link endpoints inside block $b$, whereas a closed plaquette $P_{\mu\nu}(x)$ at a block face steps one site into the adjacent block (wrapping periodically at the global $L^4$ boundary) and closes back at $x$. Every transported matrix $M_a(x) \in \{\widetilde{U}_\mu, \widetilde{U}_\mu^{(6)}, \widetilde{P}_{\mu\nu}\}$ ($a = 1,\dots,14$) therefore cancels $\Omega(x)$ and $\Omega(x\pm\hat\mu)$ identically and transforms purely in the adjoint representation at the block anchor:
\begin{equation}
M_a(x) \mapsto \Omega\bigl(x_0(b)\bigr)\, M_a(x)\, \Omega^\dagger\bigl(x_0(b)\bigr).
\label{eq:ma_transform}
\end{equation}
This $14$-matrix set is a chosen local feature basis rather than a unique requirement, since any collection of anchor-adjoint links or closed loops preserves the same exact equivariance. These $14$ matrices per site do not enter the Transformer directly, instead bypassing the backbone to serve as the per-site matrix basis in Step~4. To form the Transformer's input token for block $b$, we extract three color-singlet invariants ($\|M_a\|_F$, $\frac{1}{3}\mathrm{Re}\,\Tr M_a$, and $\frac{1}{3}\mathrm{Im}\,\Tr M_a$) from each $M_a(x)$, giving $m(x) \in \mathbb{R}^{42}$, alongside $s(x) \in \mathbb{R}^{28}$ containing the real and imaginary traces $\frac{1}{3}\Tr P_{\mu\nu}(x)$ and $\frac{1}{3}\Tr P_{\mu\nu}^{(6)}(x)$ ($24$ channels) plus four scalar $(\kappa, L)$ metadata channels ($70$ real invariants per fine site). Pooling over all $256$ fine sites of block $b$ computes componentwise block means, standard deviations, and four-dimensional linear dipole moments,
\begin{align}
\bar{f}_b &= \tfrac{1}{256}\!\sum_{x\in b} f(x), \quad
\sigma_{f,b}^2 = \tfrac{1}{256}\!\sum_{x\in b}\bigl(f(x) - \bar{f}_b\bigr)^2, \label{eq:pool_moments}\\
d_{b,\mu} &= \tfrac{1}{256}\!\sum_{x\in b} \xi_\mu(x)\, s(x), \quad
\xi_\mu(x) = \tfrac{2}{3}\Delta_\mu - 1, \label{eq:pool_dipole}
\end{align}
for $f \in \{s, m\}$ and $\mu \in \{0,1,2,3\}$, concatenated into a single $252$-component real feature vector per $4^4$ block ($28+28+112+42+42 = 252$):
\begin{equation}
z_b = \bigl[\,\bar{s}_b,\; \sigma_{s,b},\; \{d_{b,\mu}\}_{\mu=0}^3,\; \bar{m}_b,\; \sigma_{m,b}\,\bigr] \in \mathbb{R}^{252}.
\label{eq:zb_token}
\end{equation}
The means and standard deviations summarize average local action and intra-block roughness, while the centered coordinates $\xi_\mu(x) \in \{-1, -\tfrac{1}{3}, +\tfrac{1}{3}, +1\}$ ($\sum_{\Delta_\mu=0}^{3}\xi_\mu = 0$) make the dipoles $d_{b,\mu}$ orthogonal to $\bar{s}_b$ and bounded to $O(1)$ scale, preserving directional gradients across the $4^4$ block (such as curvature concentrated near one block face) that mean and variance pooling alone would discard. By cyclic invariance of the trace and unitary invariance of the Frobenius norm, $\Omega(x_0(b))$ cancels in every entry of $m(x)$ [Eq.~\eqref{eq:ma_transform}] and $\Omega(x)$ cancels in every plaquette trace of $s(x)$ (while the $(\kappa, L)$ channels are independent of $U$), so $s[U^\Omega](x) = s[U](x)$ and $m[U^\Omega](x) = m[U](x)$ at every fine site $x$. Because Eqs.~\eqref{eq:pool_moments}--\eqref{eq:pool_dipole} pool these site invariants using only gauge-independent spatial weights, the resulting block token satisfies $z_b[U^\Omega] = z_b[U]$ identically under arbitrary site-local $\SU(3)$ gauge transformations. A two-layer \texttt{SiLU} MLP ($252 \to d_{\mathrm{model}} \to d_{\mathrm{model}}$) embeds the $N = L_b^4$ block tokens into the Transformer's hidden width $d_{\mathrm{model}} = 384$ on the coarse grid $\Lambda_c = \mathbb{Z}_{L_b}^4$.

\smallskip
\noindent\textit{Step 4: Anchor-adjoint synthesis, covariant de-tokenization, and block orthonormalization.} For each chirality sector $\chi \in \{+,-\}$, fine spin index $s \in \{0,1\}$, and coarse mode $m \in \{0,\dots,M_{\mathrm{modes}}-1\}$ ($M_{\mathrm{modes}}=2$, giving $6+6$ chiral columns per block), the learned FiLM fine-site decoder (Sec.~\ref{sec:arch_backbone}) maps the Transformer's block context $h_b$ and per-site invariants $(s(x), m(x))$ to gauge-invariant complex scalar coefficients $c_{0,s,m}^{(\chi)}(x)$ and $\{c_{a,s,m}^{(\chi)}(x)\}_{a=1}^{14}$ (with $c_0$ initialized around a smooth residual envelope matching the zero-weight \texttt{Polar-APE6} tree), synthesizing a $3\times 3$ anchor-frame color matrix
\begin{equation}
\bigl(W_x^{(\chi)}\bigr)_{s,m} = c_{0,s,m}^{(\chi)}(x)\, I_3 + \sum_{a=1}^{14} c_{a,s,m}^{(\chi)}(x)\, M_a(x).
\label{eq:wx_synth}
\end{equation}
Each site is then transported back to its local color frame via
\begin{equation}
\bigl(\widetilde{P}_x^{(\chi)}\bigr)_{s,m} = V_x^\dagger\, \bigl(W_x^{(\chi)}\bigr)_{s,m},
\label{eq:detokenize}
\end{equation}
followed by symmetric (L\"owdin) polar block-orthonormalization independently within each chiral sector,
\begin{equation}
P_x^{(\chi)} = \widetilde{P}_x^{(\chi)}\bigl(G_b^{(\chi)}\bigr)^{-1/2}, \quad
G_b^{(\chi)} = \sum_{x\in b} \widetilde{P}_x^{(\chi)\dagger}\widetilde{P}_x^{(\chi)},
\label{eq:polar_ortho}
\end{equation}
where the inverse square root of the regularized $6\times 6$ block Gram matrix ($G_b^{(\chi)} + 10^{-5} I_6$) is evaluated via $12$-step coupled Newton-Schulz iteration ($Y_0 = G_b^{(\chi)} / \Tr G_b^{(\chi)}$, $Z_0 = I_6$, $T_k = \frac{1}{2}(3I_6 - Z_k Y_k)$, $Y_{k+1} = Y_k T_k$, $Z_{k+1} = T_k Z_k$, giving $(G_b^{(\chi)})^{-1/2} \approx Z_{12}\,(\Tr G_b^{(\chi)})^{-1/2}$). Because this iteration uses only batched $6\times 6$ matrix multiplications in \texttt{FP32} (without eigendecomposition or host synchronization), it is fast on GPU and smoothly differentiable for end-to-end backpropagation through the orthonormalization step during training, while guaranteeing $P^\dagger P = I$ and $\gamma_5 P = P \gamma_{5,c}$.

\smallskip
To verify exact local $\SU(3)$ gauge equivariance, observe that the Transformer backbone and FiLM decoder act solely on the strictly gauge-invariant features $\{z_b, s(x), m(x)\}$ and fixed intra-block coordinates $\xi(x)$, so all scalar coefficients $c_{0,s,m}^{(\chi)}(x)$ and $c_{a,s,m}^{(\chi)}(x)$ are strictly invariant under an arbitrary site-local gauge transformation $U \mapsto U^\Omega$, regardless of the layers inside the backbone.
Combining Eq.~\eqref{eq:ma_transform} with Eq.~\eqref{eq:wx_synth} therefore implies that each $3\times 3$ color block of $W_x^{(\chi)}$ transforms covariantly in the adjoint representation at the block anchor,
\begin{equation}
\bigl(W_x^{(\chi)}[U^\Omega]\bigr)_{s,m} = \Omega(x_0)\, \bigl(W_x^{(\chi)}[U]\bigr)_{s,m}\, \Omega^\dagger(x_0),
\label{eq:wx_transform}
\end{equation}
with $x_0 \equiv x_0(b)$, or in $6\times 6$ block notation $W_x^{(\chi)}[U^\Omega] = (I_2 \otimes \Omega(x_0))\, W_x^{(\chi)}[U]\, \Omega_b^\dagger$, where $\Omega_b = I_{M_{\mathrm{modes}}} \otimes \Omega(x_0)$ is a block-constant unitary matrix on the coarse columns of block $b$.
Substituting Eqs.~\eqref{eq:vx_transform} and~\eqref{eq:wx_transform} into Eq.~\eqref{eq:detokenize} cancels the interior anchor factor $\Omega^\dagger(x_0)\, \Omega(x_0) = I_3$ between $V_x^\dagger$ and $W_x^{(\chi)}$, leaving $\Omega_b^\dagger$ strictly on the right (the coarse-column index):
\begin{equation}
\widetilde{P}_x^{(\chi)}[U^\Omega] = \bigl(I_2 \otimes \Omega(x)\bigr)\, \widetilde{P}_x^{(\chi)}[U]\, \Omega_b^\dagger.
\label{eq:equiv_raw}
\end{equation}
Equation~\eqref{eq:equiv_raw} shows that $\widetilde{P}$ is strictly gauge-equivariant as a two-grid operator, transforming covariantly under the fine-grid rotation $\Omega(x)$ on the left and under the coarse-grid anchor rotation $\Omega^\dagger(x_0)$ on the right, analogous to a parallel transporter carrying color from coarse block $b$ to fine site $x$.

Inside the block Gram matrix $G_b^{(\chi)}$ of Eq.~\eqref{eq:polar_ortho}, the fine-site factor $(I_2 \otimes \Omega^\dagger(x))(I_2 \otimes \Omega(x)) = I_6$ cancels at every site, yielding $G_b^{(\chi)}[U^\Omega] = \Omega_b\, G_b^{(\chi)}[U]\, \Omega_b^\dagger$.
Because the regularization $G_b^{(\chi)} + 10^{-5} I_6$, the trace normalization $\Tr G_b^{(\chi)}$, and every step of the coupled Newton-Schulz polynomial iteration commute with unitary conjugation $\Omega_b (\cdot) \Omega_b^\dagger$, the $12$-step inverse square root satisfies $(G_b^{(\chi)}[U^\Omega])^{-1/2} = \Omega_b (G_b^{(\chi)}[U])^{-1/2} \Omega_b^\dagger$ identically (even at finite iteration count).
Multiplying Eq.~\eqref{eq:equiv_raw} on the right by $(G_b^{(\chi)}[U^\Omega])^{-1/2}$ cancels the inner $\Omega_b^\dagger \Omega_b = I_6$, so the orthonormalized prolongator inherits the exact same two-grid equivariance, $P[U^\Omega] = \Omega\, P[U]\, \Omega_c^\dagger$, where $\Omega_c = \bigoplus_{b\in\Lambda_c} (I_{2 M_{\mathrm{modes}}} \otimes \Omega(x_0(b)))$.
Consequently, $\Omega_c$ cancels identically in the orthogonal projector onto $\mathrm{span}(P)$,
\begin{equation}
P[U^\Omega]\, P^\dagger[U^\Omega] = \Omega\, P[U]\, P^\dagger[U]\, \Omega^\dagger,
\label{eq:equiv_proj}
\end{equation}
transforms the Galerkin coarse operator by a block-diagonal unitary similarity transformation $\Dc[U^\Omega] = \Omega_c\, \Dc[U]\, \Omega_c^\dagger$ (leaving its entire spectrum strictly gauge-invariant), and renders the coarse-grid correction $P \Dc^{-1} P^\dagger$ strictly covariant on the fine grid at $O(N)$ boundary cost (numerical verification to machine precision and boundary timing are reported in Sec.~\ref{sec:results}).
Thus all four structural constraints of the chirality-split prolongator ($4^4$ block-diagonal support, $\gamma_5 P = P \gamma_{5,c}$, block-column orthonormality $P^\dagger P = I$, and two-grid local $\SU(3)$ equivariance) hold by construction for any network weights $\theta$, leaving training [Eq.~\eqref{eq:ir_loss}] solely to align $\mathrm{span}(P)$ with the near-null subspace of $D[U]$.

Lehner and Wettig~\cite{lehner2024} introduced a related $4^4$-block anchor-corner parallel-transport pooling layer built from multi-level stout-smeared ordered and interleaved paths, per-configuration gauge-invariant spin weights, and Galerkin coarsening, noting as future work that predicting those weights directly from $U$ with a gauge-invariant network could reduce multigrid setup cost.
Here we train an amortized network directly from $U$ without labeled inverse solves, expand the intra-block parameterization from spin-only weights to the $14$-matrix anchor-adjoint color basis $M_a(x)$ built from a single \texttt{Polar-APE6} spanning tree, enforce exact chirality-split orthonormality ($P^\dagger P = I$), and deploy the resulting prolongators zero-shot inside \texttt{QUDA} on $48^4$ and $64^4$ lattices.

This boundary-canonicalization design contrasts with existing per-layer gauge-equivariant lattice architectures~\cite{favoni2022,abbott2022,lehner2024,pfahler2026,nagai2025cask}, which compose custom group-covariant layers $L_d \circ \cdots \circ L_1$ that propagate gauge-covariant (colored) features via parallel-transport or Wilson-staple operations at every depth.
That per-layer machinery is structurally required when a neural network acts directly on fine-grid colored spinors across long distances (for example, matrix-free neural preconditioners $M_\theta[U]r$ applied on every Krylov iteration~\cite{lehner2024,pfahler2026}, 2D pseudofermion normalizing flows~\cite{abbott2022}, or general multi-hop Wilson-loop observables~\cite{favoni2022}).
By contrast, boundary canonicalization exchanges only gauge-invariant scalar messages between $4^4$ blocks inside the Transformer backbone and restricts intra-block color synthesis [Eq.~\eqref{eq:wx_synth}] to a scalar-weighted linear combination of $I_3$ and the $14$ local matrices $M_a(x)$.
For adaptive multigrid prolongator setup, this restriction matches the underlying linear algebra. Babich's prolongator $P$ is strictly block-diagonal (each column is supported inside a single $4^4$ block $b$), while all exact inter-block color transport is computed analytically by the Galerkin coarse operator $\Dc = P^\dagger D[U] P$. Inside each block, our $V_x$ and $M_a(x)$ basis already incorporates multi-hop \texttt{Polar-APE6} staples and local curvature.
We therefore trade the general inter-block colored expressivity of per-layer equivariant networks for $O(N)$ boundary cost and unmodified FlashAttention and dense cuBLAS Tensor-Core GEMMs operating on scalar gauge-invariant context (local plaquette action, imaginary plaquette traces, and their intra-block spatial gradients, summarized in Table~\ref{tab:equiv_tradeoff}).
We do not benchmark per-layer equivariant architectures directly on prolongator setup in this work. Instead, Sec.~\ref{sec:results} evaluates empirically whether this boundary-canonicalized intra-block basis suffices for near-chiral multigrid deflation against \texttt{QUDA} baselines and a parameter-matched stock ViT ablation.

\begin{table*}[t]
\centering
\caption{Complementary architectural trade-off between per-layer gauge-equivariant networks and boundary local-frame canonicalization (\textsc{Gauge-RICE}).}
\label{tab:equiv_tradeoff}
\resizebox{\textwidth}{!}{%
\begin{tabular}{@{}lcccc@{}}
\toprule
Design & Equivariant Form & Inter-Block Color Transport & GPU Primitives & Natural Scope \\
\midrule
Per-layer equivariant~\cite{favoni2022,abbott2022,lehner2024,pfahler2026,nagai2025cask} & $L_d \circ \cdots \circ L_1$ & Parallel transport in every layer & Custom transport / staple & Direct spinor ops, flows, loops \\
Boundary frame (\textsc{Gauge-RICE}) & $V^\dagger \bigl(c_0 I_3 + \sum_{a=1}^{14} c_a M_a\bigr)$ & Exact analytic $\Dc = P^\dagger D P$ & Stock FlashAttn + GEMM & Block-diagonal MG setup $P[U]$ \\
\bottomrule
\end{tabular}%
}
\end{table*}

\subsection{4D Toroidal Physical-Scale Non-Aliasing RoPE}

To support zero-shot transfer across lattice sizes ($L = 16, 32, 48, 64$) on a periodic four-dimensional coarse torus $\Lambda_c = \mathbb{Z}_{L_b}^4$ ($L_b = L/4$), we use a periodic rotary position embedding (RoPE) calibrated in physical coarse-lattice units rather than normalized grid coordinates $[0, 1]$, adapting the physical-coordinate multi-axis RoPE formulation of~\cite{gajula2026,lasscock2026image} to periodic spacetime tori.
In normalized-coordinate RoPE, changing $L_b$ rescales the physical wavelength associated with each frequency channel. Similarly, rounding periodic frequencies onto integer modes up to $k = L_b / 2$ aliases onto the checkerboard Nyquist mode ($\theta = \pi x_\mu$) on small training crops ($L_b = 4$).

For head half-dimension $d_h/2 = 24$ ($8$ heads, $d_{\mathrm{model}} = 384$) and channel index $j \in \{0,\dots,d_h/2-1\}$, we assign each channel an integer toroidal wavenumber $k_{\mathrm{int}}(j)$ and rotation angle $\theta_j(x_\mu) = \frac{2\pi k_{\mathrm{int}}(j)}{L_b}\, x_\mu$ along each axis $\mu \in \{0,1,2,3\}$ via
\begin{align}
\omega_{\mathrm{base}}(j) &= \tfrac{\pi}{8}\exp\!\bigl[\tfrac{j}{d_h/2 - 1}\ln 6\bigr] \in \bigl[\tfrac{\pi}{8},\, \tfrac{3\pi}{4}\bigr], \label{eq:rope_band}\\
s(\kappa) &= \mathrm{clip}\!\bigl(1 + 0.15\ln\tfrac{\kappa_c^{\mathrm{val}} - \kappa}{\kappa_c^{\mathrm{val}} - 0.1595},\, 0.70,\, 1.15\bigr), \label{eq:rope_kappa}\\
k_{\mathrm{int}}(j) &= \min\!\bigl(\lfloor \tfrac{L_b}{2\pi} s(\kappa)\omega_{\mathrm{base}}(j) + 10^{-4}\rfloor,\lfloor\tfrac{L_b - 1}{2}\rfloor\bigr), \label{eq:rope_quant}
\end{align}
with $\kappa_c^{\mathrm{val}} = 0.16035$ (evaluated with $\kappa_{\mathrm{c}}^{\mathrm{val}} - \kappa$ floored at $10^{-4}$).
This calibration has three features:
(i) the base band spans wavelengths from $16$ coarse blocks ($64$ fine sites) down to strictly below Nyquist ($3\pi/4 < \pi$), and the upper clamp $\lfloor(L_b - 1)/2\rfloor$ excludes the checkerboard Nyquist mode $k = L_b / 2$ for every even $L_b$;
(ii) $s(\kappa)$ applies a bounded logarithmic frequency shift anchored at $\kappa_c^{\mathrm{val}} = 0.16035$ so that active wavelengths lengthen monotonically as the valence quark mass decreases; and
(iii) flooring without clamping $k_{\mathrm{int}} = 0$ upward maps unresolved long wavelengths ($s(\kappa)\omega_{\mathrm{base}} < 2\pi / L_b$) to zero-angle identity rotations (content-only attention) on $16^4$--$32^4$ training volumes, while activating those channels at their physical coarse-lattice wavelengths when evaluated zero-shot on $48^4$ and $64^4$ lattices (ablated against no-RoPE and legacy periodic-RoPE variants in Sec.~\ref{sec:results}).

\subsection{Isotropic 4D Axial ViT Backbone and FiLM Fine-Site Decoder}
\label{sec:arch_backbone}

Our primary architecture ($19.55\,\mathrm{M}$ parameters) is an isotropic 4D axial ViT, a flat-resolution Transformer operating on the single coarse token grid $X \in \mathbb{R}^{L_b \times L_b \times L_b \times L_b \times d_{\mathrm{model}}}$ ($d_{\mathrm{model}} = 384$, $8$ layers, $8$ heads, $d_h = 48$, $d_{\mathrm{ff}} = 1{,}056$), with no hierarchical U-Net downsampling or upsampling pyramid.
Flat-resolution (isotropic) Vision Transformers have been adopted for physical foundation models such as subsurface geophysics~\cite{gajula2026,lasscock2026image}, while factorized multidimensional attention has been used in axial Transformers~\cite{ho2019axial} and PDE operator learning (\textsc{FactFormer}~\cite{li2023factformer}).

Because all four Euclidean spacetime axes of $\mathbb{Z}_{L_b}^4$ are symmetric and periodic, we use symmetric periodic operations without causal sequence masking.
Each of the eight isotropic Transformer blocks applies three sublayers in sequence:

\smallskip
\noindent\textit{1. Nine-point periodic local stencil (\texttt{Periodic4DConv}).} With $\hat{X} = \mathrm{RMSNorm}(X)$ and symmetric nearest-neighbor averages $\bar{X}_\pm(b) = \frac{1}{4}\sum_{\mu=0}^{3} \hat{X}(b \pm \hat\mu)$ on $\mathbb{Z}_{L_b}^4$,
\begin{equation}
X' = X + W_{\mathrm{out}}\,\mathrm{SiLU}\!\bigl(W_0 \hat{X} + W_+ \bar{X}_+ + W_- \bar{X}_-\bigr),
\label{eq:conv4d}
\end{equation}
coupling adjacent $4^4$ blocks across all eight faces while preserving axis-permutation symmetry.

\smallskip
\noindent\textit{2. Parallel 4D axial attention.} With $\hat{X}' = \mathrm{RMSNorm}(X')$, we run fused 1D scaled dot-product attention (FlashAttention~\cite{dao2022flash}) with QK-\texttt{RMSNorm} and toroidal RoPE [Eq.~\eqref{eq:rope_quant}] in parallel along each spacetime axis $\mu \in \{0,1,2,3\}$ ($L_b^3$ lines of length $L_b$) and average the four directional outputs symmetrically:
\begin{equation}
X'' = X' + W_O \!\left(\frac{1}{4}\sum_{\mu=0}^{3} \mathrm{Attn}_\mu(\hat{X}')\right).
\label{eq:axial_attn}
\end{equation}
Unlike sequential axis factorizations~\cite{ho2019axial} or pooled mode-product projections~\cite{li2023factformer}, parallel symmetric averaging in Eq.~\eqref{eq:axial_attn} preserves exact four-dimensional hypercubic axis-permutation symmetry across all four Euclidean directions.
Although each attention sublayer couples only tokens along a single coordinate line, composing four axial layers yields a full four-dimensional receptive field connecting any pair of blocks $(t,z,y,x)$ and $(t',z',y',x')$ on $\Lambda_c$ (twice over across our $8$-layer depth), reducing attention complexity from $O(N^2)$ to $O(N L_b)$ ($N = L_b^4$) and avoiding a $10\times$ quadratic blow-up from $48^4$ ($N = 20{,}736$) to $64^4$ ($N = 65{,}536$).

\smallskip
\noindent\textit{3. SwiGLU feed-forward network.} With $\hat{X}'' = \mathrm{RMSNorm}(X'')$,
\begin{equation}
X_{\mathrm{out}} = X'' + W_{\mathrm{ff,out}}\!\Bigl(\mathrm{SiLU}\bigl(W_{\mathrm{ff},1}\hat{X}''\bigr) \odot W_{\mathrm{ff},2}\hat{X}''\Bigr).
\label{eq:swiglu}
\end{equation}
A final \texttt{RMSNorm} after the eighth block yields the coarse context vector $h_b \in \mathbb{R}^{384}$ for each $4^4$ block $b \in \Lambda_c$.

To recover fine-site detail inside each block without running attention at $256\times$ higher resolution, a FiLM fine-site unpatchify decoder~\cite{perez2018film} maps $h_b$ to per-block scale and shift vectors ($d_{\mathrm{fine}} = 32$),
\begin{equation}
(\tilde{\gamma}_b, \beta_b) = W_{\mathrm{film}}\, h_b, \qquad \gamma_b = 1 + 0.5\tanh(\tilde{\gamma}_b),
\label{eq:film_params}
\end{equation}
and modulates the $85$-dimensional site feature vector $u(x) = \bigl[s(x),\, m(x),\, \phi_{15}(\xi(x))\bigr] \in \mathbb{R}^{85}$, where $\phi_{15}(\xi(x)) = \bigl[1,\, \{\xi_\mu\},\, \{\xi_\mu^2 - 0.555\},\, \{\xi_\mu\xi_\nu\}_{\mu<\nu}\bigr] \in \mathbb{R}^{15}$ is a fixed centered intra-block polynomial basis:
\begin{equation}
h_f(x) = \mathrm{SiLU}\!\Bigl(\gamma_b \odot \mathrm{SiLU}\bigl(W_{\mathrm{site}}\, u(x) + b_{\mathrm{site}}\bigr) + \beta_b\Bigr).
\label{eq:film_site}
\end{equation}
A linear head maps $h_f(x) \in \mathbb{R}^{32}$ to the complex scalar weights $c_{a,s,m}^{(\chi)}(x)$ ($a = 1,\dots,14$) and the site-level term of $c_{0,s,m}^{(\chi)}(x)$ in Eq.~\eqref{eq:wx_synth}, while a coarse spatial head projects $h_b$ onto $\phi_{15}(\xi(x))$ and adds the smooth residual envelope to $c_{0,s,m}^{(\chi)}(x)$.
The physics-gated optimization ledger that guided these architectural choices, including both positive gains and negative diagnostic results, is detailed in Appendix~\ref{app:autoresearch}.

\section{Reference Compute Architecture, QUDA Baseline, and Mixed-Precision Co-Design}
\label{sec:blackwell}

\subsection{Blackwell GB10 Reference Architecture and Datacenter Commonality}

All training, solver benchmarks, live HMC runs, and spectroscopy measurements were performed on a single unified-memory NVIDIA DGX Spark workstation powered by the NVIDIA GB10 Grace-Blackwell superchip (GPU compute capability \texttt{sm\_121} / $12.1$, $20$-core ARMv9 CPU with Cortex-X925 and Cortex-A725 cores, $128\,\mathrm{GB}$ coherent unified \texttt{LPDDR5X} memory, CUDA $13.0$, driver $580.95.05$).

Both \texttt{GB10} (\texttt{sm\_121}) and datacenter Blackwell systems (\texttt{B200} and \texttt{GB200 NVL72}, \texttt{sm\_100}) incorporate fifth-generation Tensor Cores with native ultra-low-precision numerical formats (\texttt{BF16}, \texttt{FP16}, \texttt{FP8} E4M3, and 4-bit \texttt{NVFP4} E2M1)~\cite{nvidia_blackwell2024,nvidia_gb10_2025,nvidia_nvfp4_2025} (see Appendix~\ref{app:blackwell} for roofline details).
At the same time, GB10 operates under tighter memory bandwidth ($273\,\mathrm{GB/s}$ \texttt{LPDDR5X} vs.\ $7.7$--$8\,\mathrm{TB/s}$ \texttt{HBM3e}) and shared host+device memory ($128\,\mathrm{GB}$ unified vs.\ $180$--$186\,\mathrm{GB}$ dedicated \texttt{HBM3e} per B200/GB200 GPU).
Because GB10 is more tightly constrained in both bandwidth and memory capacity than datacenter Blackwell nodes, mixed-precision compression and peak-memory reductions that fit $64^4$ HMC on a single GB10 directly address the per-GPU memory and bandwidth limits of larger Blackwell systems, while multi-GPU communication remains outside the scope of this single-GPU study.
Throughout this section and Sec.~\ref{sec:results}, experiment identifiers (\texttt{EXP01}--\texttt{EXP22}) refer to the individual ablation, architecture, and systems runs documented in Appendix~\ref{app:autoresearch} (Table~\ref{tab:autoresearch_ledger}).

\subsection{\texttt{QUDA} as Starting Point and Surgical Integration Boundary}

To maintain exact baseline comparisons and preserve verified lattice physics, we integrate our preconditioning module directly into our C++/CUDA HMC and hadron spectroscopy drivers built atop \texttt{QUDA}, as illustrated in Fig.~\ref{fig:arch}(a).

All reference Dirac solvers (\texttt{QUDA EO-CG} in \texttt{FP64}, \texttt{FP32}, and \texttt{FP16} with \texttt{RECONSTRUCT\_12} and $\delta_{\mathrm{rel}} = 0.1$, \texttt{QUDA} BiCGStab, and classical 2-level $4^4$-blocked \texttt{QUDA-MG} with $n_{\mathrm{vec}} = 24$, spin block $2$, single-precision \texttt{BiCGStab} null-vector setup to $\mathrm{tol} = 5\times 10^{-6}$ using $1$ setup iteration and $1$ block orthonormalization, $4$ post-MR smoother steps, and \texttt{GCR}(10) outer / \texttt{GCR}(16) coarse solvers), all exact \texttt{FP64} gauge and pseudofermion forces, exact $\SU(3)$ link exponentiation and reunitarization, Sexton-Weingarten Omelyan integration, Metropolis Hamiltonian $H$ evaluation, and Wilson-flow and hadronic contraction measurements execute unmodified upstream \texttt{QUDA} ($1.1.0$, commit \texttt{c8e10c3cb}) CUDA kernels compiled for \texttt{sm\_121}, wrapped by our host-side C++ HMC and spectroscopy drivers.

Our custom CUDA/C++ preconditioning module intercepts only the linear solve $(D^\dagger D)x = \phi$ (or direct $Dx = b$ for quark propagators), replacing \texttt{QUDA EO-CG} or \texttt{QUDA-MG} setup with our cuBLAS/CUDA Tensor-Core \textsc{Gauge-RICE} prolongator generator and our custom CUDA reduced-precision two-level Galerkin V-cycle before returning the converged \texttt{FP64} solution spinor to \texttt{QUDA}. On unified memory, we disable \texttt{QUDA}'s persistent device and pinned memory pools (\texttt{QUDA\_ENABLE\_DEVICE\_MEMORY\_POOL=0}, \texttt{QUDA\_ENABLE\_PINNED\_MEMORY\_POOL=0}) so memory is reclaimed between HMC phases.

\subsection{Mapping Both Halves of Blackwell Silicon with Exact \texttt{FP64} Defect Correction}

\begin{figure*}[t]
\centering
\includegraphics[width=\textwidth]{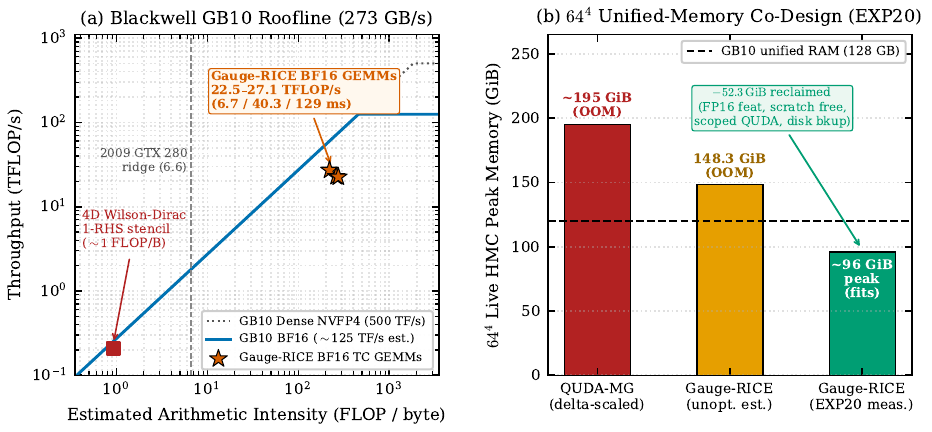}
\caption{(a) Blackwell \texttt{GB10} roofline ($273\,\mathrm{GB/s}$ unified \texttt{LPDDR5X} vs.\ $125\,\mathrm{TFLOP/s}$ dense \texttt{BF16} and $500\,\mathrm{TFLOP/s}$ dense \texttt{NVFP4}), contrasting the $\sim 1\,\mathrm{FLOP/byte}$ memory-bandwidth-bound $1$-RHS Wilson-Dirac stencil against our measured \textsc{Gauge-RICE} \texttt{BF16} Tensor-Core GEMMs ($22.5$--$27.1\,\mathrm{TFLOP/s}$ across $32^4$--$64^4$, finishing in $6.7$--$129\,\mathrm{ms}$). (b) Unified-memory peak footprint on $64^4$ ($V = 16.78\,\mathrm{M}$ sites), where classical \texttt{QUDA-MG} requires $\sim 195\,\mathrm{GiB}$ (volume-scaled from $48^4$, exceeding $128\,\mathrm{GB}$) whereas our unified-memory optimizations (zero iteration loss in \texttt{FP8+FP16}; Table~\ref{tab:memdiet}) reclaim $52.3\,\mathrm{GiB}$ and fit live $64^4$ near-critical ($\kappa = 0.1602$) Hasenbusch HMC at $\sim 96\,\mathrm{GiB}$ peak RAM inside $128\,\mathrm{GB}$ unified memory.}
\label{fig:roofline}
\end{figure*}

Our solver maps each phase of the calculation to the Blackwell subsystem matched to its arithmetic intensity (Fig.~\ref{fig:roofline}).

\smallskip
\noindent\textit{1. Reduced-precision Tensor Cores for MG setup.} Our cuBLAS/CUDA inference path executes all dense Transformer projections in \texttt{BF16} with \texttt{FP32} accumulation (\texttt{CUDA\_R\_16BF}, \texttt{CUBLAS\_COMPUTE\_32F}) on fifth-generation Tensor Cores. Direct CUDA-event profiling on \texttt{GB10} measures $0.182\,\mathrm{TFLOP}$ of \texttt{BF16} GEMMs executing in $6.70\,\mathrm{ms}$ ($27.14\,\mathrm{TFLOP/s}$) on $32^4$, $0.920\,\mathrm{TFLOP}$ in $40.27\,\mathrm{ms}$ ($22.86\,\mathrm{TFLOP/s}$) on $48^4$, and $2.909\,\mathrm{TFLOP}$ in $129.15\,\mathrm{ms}$ ($22.52\,\mathrm{TFLOP/s}$) on $64^4$. Because the Transformer GEMMs finish in only $6.0\%$--$7.2\%$ of the neural forward pass ($111.9\,\mathrm{ms}$ on $32^4$, $574.2\,\mathrm{ms}$ on $48^4$, $1.79\,\mathrm{s}$ on $64^4$), full prolongator setup (including \texttt{Polar-APE6} feature extraction, $O(N)$ covariant de-tokenization, polar orthonormalization, and Galerkin $\Dc$ assembly) executes in $0.23$--$0.24\,\mathrm{s}$ on $32^4$, $1.51\,\mathrm{s}$ ($1.93$--$2.00\,\mathrm{s}$ in low-memory transient-allocation mode) on $48^4$ ($75\times$--$91\times$ faster than pinned \texttt{QUDA-MG} at $149.8$--$180.4\,\mathrm{s}$ on thermalized $48^4$), and $6.14$--$6.35\,\mathrm{s}$ on $64^4$.

\smallskip
\noindent\textit{2. Blackwell \texttt{FP8} and 4-bit \texttt{FP4} (\texttt{E2M1}) for the bandwidth-bound V-cycle.} Because $1$-RHS Wilson-Dirac Dslash has arithmetic intensity near $1\,\mathrm{FLOP/byte}$, V-cycle runtime is governed by off-chip memory traffic. Extending \texttt{QUDA}'s 16-bit and 8-bit fixed-point mixed-precision lineage~\cite{clark2010,clark2016,tu2021}, our custom CUDA V-cycle stores gauge links $U$ in native \texttt{FP8} (E4M3) or hardware 4-bit \texttt{FP4} (E2M1, fixed global scale $6.0$ for unitary links), the prolongator $P$ in \texttt{FP16} or 4-bit \texttt{E2M1} with per-$4^4$-block-column \texttt{FP32} scaling, and V-cycle spinors in \texttt{FP16}/\texttt{FP32} or block-quantized \texttt{INT8-Q}. This compresses the V-cycle working set by $3.2\times$ ($474 \to 149\,\mathrm{MB}$ on $32^4$; $7.59 \to 2.39\,\mathrm{GB}$, or $7.07 \to 2.22\,\mathrm{GiB}$, on $64^4$), directly reducing memory traffic across \texttt{LPDDR5X}.

\smallskip
\noindent\textit{3. Exact \texttt{FP64} outer defect correction.} The quark solution spinor $x$ is kept permanently in \texttt{FP64}. Each outer iterative-refinement cycle evaluates the exact \texttt{FP64} residual $r = \phi - (D^\dagger D)_{\mathrm{FP64}}\, x$ in \texttt{QUDA}, rescales it to unit norm $\hat{r} = r/\|r\|$, calls our low-precision MG solver sequentially on $D^\dagger y = \hat{r}$ and $D\,\delta\hat{x} = y$ (each reaching inner tolerance $\sim 10^{-4}$--$10^{-5}$ in $\sim 10$--$66$ MG-preconditioned Krylov steps), and accumulates $x \leftarrow x + \|r\|\,\delta\hat{x}$ in \texttt{FP64}. Because MG substantially compresses the effective condition number, each inner solve finishes before \texttt{FP8}/4-bit \texttt{FP4} quantization noise can stall Krylov orthogonality, reducing $\|r\|$ by three to four orders of magnitude per outer cycle. Two to three outer refinement cycles therefore reach $\|r\|/\|\phi\| \le 10^{-8}$ for intermediate molecular-dynamics force evaluations along the trajectory (preserving symplectic reversibility) and $\le 10^{-10}$ at the initial and final Metropolis endpoints, where the converged \texttt{FP64} spinor $x$ enters the exact \texttt{FP64} Hamiltonian
\begin{equation}
H = \frac{1}{2}\sum_{x,\mu} \Tr\bigl[\pi_\mu^2(x)\bigr] + S_{\mathrm{gauge}}[U] + \phi^\dagger x,
\label{eq:hamiltonian}
\end{equation}
preserving exact detailed balance up to the outer \texttt{FP64} solver tolerance.

\subsection{Unified-Memory Co-Design}

At $64^4$ ($16.78\,\mathrm{M}$ sites), a single double-precision gauge configuration occupies $9.0\,\mathrm{GiB}$ ($4V \times 9$ complex \texttt{FP64} entries) and a single full-lattice \texttt{FP64} quark spinor occupies $3.0\,\mathrm{GiB}$.
Holding the multigrid hierarchy alongside HMC force, momentum, and gauge-backup fields pushes classical \texttt{QUDA-MG} ($24$ fine null-space vectors) to $\sim 59$--$77\,\mathrm{GiB}$ on $48^4$ (its $61.5\,\mathrm{GiB}$ solver-memory delta alone scales by $(64/48)^4 = 3.16$ to $\sim 195\,\mathrm{GiB}$ on $64^4$), exceeding the $128\,\mathrm{GB}$ unified memory of a single GB10 workstation (Fig.~\ref{fig:roofline}(b)).
Even with \textsc{Gauge-RICE}'s smaller $N_c = 12$ two-level hierarchy, naive integration across the \texttt{QUDA}/\textsc{Gauge-RICE} boundary had an unoptimized peak footprint of $148.3\,\mathrm{GiB}$ on $64^4$ because \texttt{FP32} feature tensors, persistent MG Krylov scratch, temporary \texttt{QUDA} gauge copies, and an in-RAM Metropolis backup gauge field coexisted at peak.

Five buffer optimizations (\texttt{EXP20}, itemized in Appendix~\ref{app:impl}, Table~\ref{tab:memdiet}) reclaim $52.3\,\mathrm{GiB}$ on $64^4$ by storing \texttt{Polar-APE6} feature tensors in \texttt{FP16}, releasing MG solve scratch before \texttt{QUDA} force and drift kernels, scoping temporary \texttt{QUDA} gauge fields, streaming the Metropolis backup to disk, and trimming the Krylov workspace pool.
These changes cut setup time by $18.4\%$ on $32^4$ and $10.9\%$ on $64^4$ with zero iteration penalty in \texttt{FP8+FP16} (though compound \texttt{FP16}-feature and 4-bit rounding raises single-pass $10^{-6}$ 4-bit iterations, as detailed in Appendix~\ref{app:impl}).
Together, they bring peak $64^4$ live Hasenbusch HMC memory down from $148.3\,\mathrm{GiB}$ to $94$--$96\,\mathrm{GiB}$, and keep $48^4$ HMC near $32\,\mathrm{GiB}$ per chain so two independent $48^4$ Markov chains run concurrently inside $128\,\mathrm{GB}$ unified memory.

\section{Controlled Domain-Shift Evaluation and Live 4D Dynamical Validation}
\label{sec:results}

\subsection{Exact Physics Verification Gates}

Every solver configuration must first pass three exact physics verification gates summarized in Table~\ref{tab:gates}.
Under arbitrary site-local Haar-random $\SU(3)$ gauge transformations $\Omega(x)$, \textsc{Gauge-RICE} preserves exact coarse-projector equivariance for $\Pi = P P^\dagger$ to $2.22\times 10^{-15}$ in \texttt{FP64} and $1.91\times 10^{-6}$ in \texttt{FP32} on $32^4$ ($5.68\times 10^{-7}$ on $8^4$), compared to $1.45$ when canonical-frame parallel transport is disabled on the same Stock ViT weights.
The deployed C++/cuBLAS \texttt{BF16} path exhibits $3.56\times 10^{-3}$ 7-bit mantissa rounding, which introduces zero physics bias under exact \texttt{FP64} outer defect correction.
Outer \texttt{FP64} defect correction matches unmodified upstream \texttt{QUDA} double-precision solutions to $\le 10^{-10}$ residual across all tested quark masses, with relative propagator parity of $6.29\times 10^{-10}$ on $32^4$ and $1.59\times 10^{-9}$--$2.39\times 10^{-9}$ on $48^4$.
To quantify the spanning-tree path dependence noted in Sec.~\ref{sec:arch}, we compare the forward lexicographic tree $V_x^{(1)}$ ($x \to y \to z \to t$) against the reversed-order tree $V_x^{(2)}$ ($t \to z \to y \to x$) via the closed-loop holonomy overlap $\mathrm{ov}(x) = \frac{1}{3}\mathrm{Re}\,\mathrm{Tr}(V_x^{(1)} V_x^{(2)\dagger})$ on an equilibrium $32^4$ configuration at $\beta = 5.60$.
Replacing raw links at $\langle P \rangle = 0.570$ with \texttt{Polar-APE6} links at $\langle P \rangle = 0.988$ raises the block-wide mean overlap from $0.141$ to $0.719$ and the near-anchor overlap within $L_1 \le 4$ hops from $0.428$ to $0.951$, while the opposite corner $(3,3,3,3)$ at $12$ hops rises from $-0.001$ to $0.227$.
Thus \texttt{Polar-APE6} suppresses short-distance ultraviolet path noise in $V_x$ while genuine infrared curvature across the $4^4$ block diagonal remains non-trivial and is captured by the learned prolongator.
Finally, live HMC forward-backward trajectory reversal in our most aggressive 4-bit \texttt{FP4+INT8Q} mode on equilibrium $32^4$ at $\beta=5.60, \kappa=0.1560$ (Sexton-Weingarten Omelyan, $\tau=0.25$) achieves exact symplectic reversibility, with $\mathrm{rms}(\delta U) = 9.04\times 10^{-11}$, $|\Delta H_{\mathrm{rt}}| = 2.37\times 10^{-5}$, and unitarity error $2.31\times 10^{-13}$.

\begin{table}[t]
\centering
\caption{Exact physics verification gates on GB10 ($\beta = 5.60$). All \textsc{Gauge-RICE} reduced-precision modes operate inside exact \texttt{FP64} defect correction.}
\label{tab:gates}
\resizebox{\columnwidth}{!}{%
\begin{tabular}{@{}lcc@{}}
\toprule
Verification Gate & Measured Result & Status \\
\midrule
Local $\SU(3)$ equivariance (\texttt{FP64} / \texttt{FP32}) & $2.22 \times 10^{-15}$ / $1.91 \times 10^{-6}$ & \textsc{Pass} \\
Local $\SU(3)$ equivariance (deployed \texttt{BF16} C++) & $3.56 \times 10^{-3}$ (outer \texttt{FP64} exact) & \textsc{Pass} \\
Vanilla ViT (no \textsc{Gauge-RICE}) & $1.45$ & \textsc{Fail} \\
Held-out $32^4$ ($\kappa=0.1602$) exactness (C++) & $16/16$ ($\le 9.83\times 10^{-7}$) & \textsc{Pass} \\
$48^4$ propagator parity vs.\ \texttt{QUDA} ($\kappa=0.1580$) & $1.59\times 10^{-9}$ (\texttt{FP16-P}) / $2.39\times 10^{-9}$ (\texttt{FP4-P}) & \textsc{Pass} \\
HMC reversibility (\texttt{FP4+INT8Q}, $\kappa=0.1560$) & $\mathrm{rms}(\delta U) = 9.04\times 10^{-11}$ & \textsc{Pass} \\
HMC $|\Delta H_{\mathrm{rt}}|$ (\texttt{FP4+INT8Q}, $\kappa=0.1560$) & $2.37 \times 10^{-5}$ & \textsc{Pass} \\
Live $48^4$ 2-chain HMC ($27{,}504$ solves) & $\max r = 1.00\times 10^{-8}$ ($0$ breaks) & \textsc{Pass} \\
Live $64^4$ Hasenbusch ($129$ solves) & $\max r = 2.32 \times 10^{-9}$ ($0$ breaks) & \textsc{Pass} \\
\bottomrule
\end{tabular}%
}
\end{table}

\subsection{Controlled Domain-Shift Ablation: Vanilla ViT vs.\ Isotropic 4D Axial ViT}

\begin{figure*}[t]
\centering
\includegraphics[width=\textwidth]{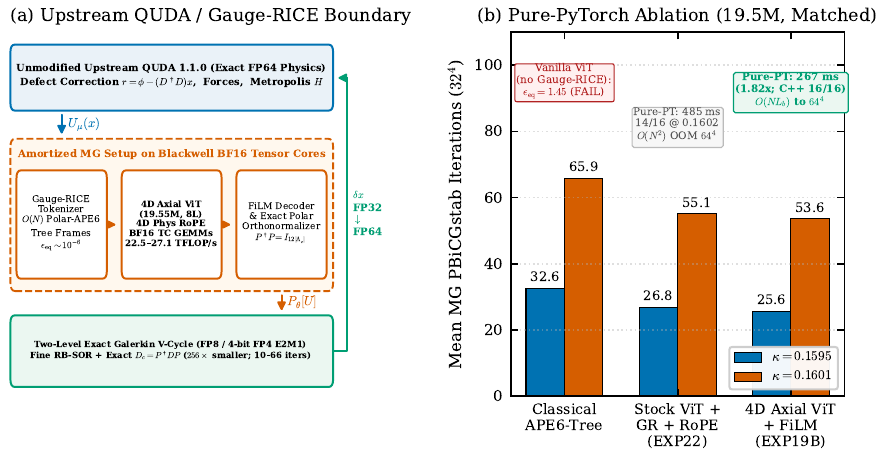}
\caption{(a) Integration boundary between unmodified upstream \texttt{QUDA} (exact \texttt{FP64} outer defect correction, fermion forces, and Metropolis $H$) and our CUDA/cuBLAS \textsc{Gauge-RICE} preconditioning module (amortized \texttt{BF16} Tensor-Core prolongator setup and bandwidth-compressed \texttt{FP8}/4-bit \texttt{FP4} Galerkin V-cycles). (b) Controlled domain-shift ablation at matched parameter count ($\approx 19.5\,\mathrm{M}$) evaluated in identical pure-PyTorch mode (custom CUDA fine-decoder disabled) on $16$ held-out $32^4$ configurations: removing \textsc{Gauge-RICE} breaks local $\SU(3)$ equivariance ($\epsilon_{\mathrm{equiv}}=1.45$), whereas equipping a generic Stock ViT (\texttt{EXP22}) with \textsc{Gauge-RICE} and 4D Physical RoPE retains $\sim 95\%$ of the iteration efficiency while the Isotropic 4D Axial ViT + \texttt{FiLM} decoder (\texttt{EXP19B}) runs $1.82\times$ faster in pure-PyTorch forward pass ($1.84\times$ on $48^4$), avoids Stock ViT's chiral-tail stall, and scales as $O(N L_b)$ to $64^4$.}
\label{fig:arch}
\end{figure*}

To separate the contribution of our two physics bridges (\textsc{Gauge-RICE} tokenization and 4D Physical-Scale RoPE) from our backbone refinements, Table~\ref{tab:ablation} and Fig.~\ref{fig:arch}(b) report a controlled three-step causal isolation at matched parameter count ($\approx 19.5\,\mathrm{M}$) and identical $1{,}500$-step ($57\,\mathrm{min}$) training on $32^4$ (all referenced \texttt{EXP} runs are defined individually in Appendix~\ref{app:autoresearch}, Table~\ref{tab:autoresearch_ledger}).

\begin{table*}[t]
\centering
\caption{Controlled domain-shift ablation at matched parameter count ($\approx 19.5\,\mathrm{M}$) and identical $1{,}500$-step training exclusively on $32^4$ ($\beta = 5.60$). All neural forward times (\texttt{NN Fwd}) and $32^4$ single-pass \texttt{FP32} solves ($16$ held-out configs, $\kappa = 0.1602$) are measured in identical pure-PyTorch runtime with custom CUDA fine-decoder extensions disabled (\texttt{GAUGE\_RICE\_DISABLE\_FAST\_CUDA=1}) for an unconfounded comparison between Stock ViT (\texttt{EXP22}) and Axial ViT (\texttt{EXP19B}). In that pure-PyTorch harness, \texttt{EXP19B} reaches $15/16$ below $10^{-6}$ ($\max r = 1.27\times 10^{-6}$) vs.\ $14/16$ with a genuine $1.94\times 10^{-3}$ stall for Stock ViT, whereas in the deployed C++/cuBLAS solver \texttt{EXP19B} achieves $16/16$ ($\max r = 9.83\times 10^{-7}$, $233\,\mathrm{ms}$ total setup). $64^4$ rows use explicitly tagged \texttt{tiled\_32} scaling (\texttt{FP8+FP16} / \texttt{FP4+INT8Q} direct \texttt{FP32}, $10^{-6}$).}
\label{tab:ablation}
\resizebox{\textwidth}{!}{%
\begin{tabular}{@{}lcccccc@{}}
\toprule
Model Variant & $\epsilon_{\mathrm{equiv}}$ (\texttt{FP32}) & $32^4$ Pure-PT Pass ($\kappa{=}0.1602$) & $32^4$ Pure-PT Fwd & $32^4$ Iters ($0.1595$/$0.1601$) & $48^4$ Pure-PT Fwd & $64^4$ Iters (\texttt{FP8} / \texttt{FP4}) \\
\midrule
Vanilla ViT (no \textsc{Gauge-RICE}) & $1.45$ & \textsc{Fail} & --- & --- & --- & --- \\
No-RoPE 4D Axial (\texttt{EXP08} / \texttt{EXP19A}) & $1.84\times 10^{-6}$ & $16/16$ (C++) & $267\,\mathrm{ms}$ & $25.3$ / $47.7$ (C++) & $1.30\,\mathrm{s}$ & $68$ / $168$ (\texttt{EXP08}) \\
Stock All-to-All ViT + Linear Head (\texttt{EXP22}, $19.46\,\mathrm{M}$) & $1.65\times 10^{-6}$ & $14/16$ ($1.94\times 10^{-3}$) & $485\,\mathrm{ms}$ & $26.8$ / $55.1$ & $2.40\,\mathrm{s}$ & $O(N^2)$ ($10\times$ blow-up) \\
\textbf{Isotropic 4D Axial ViT + \texttt{FiLM} (\texttt{EXP19B}, $19.55\,\mathrm{M}$)} & $1.91\times 10^{-6}$ & $\mathbf{15/16}$ ($1.27\times 10^{-6}$; C++ $16/16$) & $\mathbf{267\,\mathrm{ms}}$ & $\mathbf{25.6}$ / $\mathbf{53.6}$ & $\mathbf{1.30\,\mathrm{s}}$ & $\mathbf{61}$ / $\mathbf{82}$ \\
\bottomrule
\end{tabular}%
}
\end{table*}

Removing canonical-frame parallel-transport tokenization (\textsc{Gauge-RICE}) increases local $\SU(3)$ equivariance error from $1.65\times 10^{-6}$ ($2.07\times 10^{-15}$ in \texttt{FP64}) to $1.45$.
For positional encoding, legacy integer periodic RoPE (\texttt{EXP14}) aliased at Nyquist on $16^4$ crops, while removing Physical RoPE on the equal-step \texttt{EXP19A} ablation increases $64^4$ (\texttt{tiled\_32}, $\kappa=0.1602$) iterations from $61$ to $68$ ($+11.5\%$; $58.65\,\mathrm{s}$ vs.\ $64.15\,\mathrm{s}$) in \texttt{FP8} and the original no-RoPE baseline (\texttt{EXP08}) requires $2.05\times$ more iterations under 4-bit \texttt{FP4+INT8Q} ($168$ vs.\ $82$; $123.93\,\mathrm{s}$ vs.\ $63.83\,\mathrm{s}$).

Without neural weights, \texttt{Polar-APE6} parallel-transport blocks (\texttt{EXP04}) reduce $32^4$ ($\kappa=0.1560$) iterations from $293.7$ to $23.5$, but fail chiral convergence at $\kappa = 0.1601$ ($59/64$ pass), establishing the need for learned IR prolongators.
Doubling the coarse basis from $N_c = 12$ to $24$ (\texttt{EXP06}--\texttt{EXP12}) slightly increased IR overlap but exceeded L2 cache capacity and slowed end-to-end walltime, whereas $N_c = 12$ ($6+6$ chiral modes) trained with pure Eq.~\eqref{eq:ir_loss} (zero coherence penalty) achieved $16/16$ exact convergence at $\kappa = 0.1602$ in C++.

Replacing our axial backbone and \texttt{FiLM} decoder with a generic Stock All-to-All ViT and linear unpatchify head (\texttt{EXP22}) still preserves exact local equivariance ($1.65\times 10^{-6}$) and retains $\sim 95\%$ of the iteration efficiency ($26.8$ vs.\ $25.6$ iterations at $\kappa=0.1595$, and $55.1$ vs.\ $53.6$ at $\kappa=0.1601$, corresponding to $81\%$--$86\%$ of the iteration reduction relative to the zero-weight \texttt{Polar-APE6} baseline).
Thus the physics bridges, not custom backbone tricks, perform the primary IR deflation.
Conversely, evaluating both models strictly in identical pure-PyTorch mode (disabling our custom CUDA fine-decoder extension so no runtime asymmetry confounds the timing) confirms that the Isotropic 4D Axial ViT + \texttt{FiLM} head is required for practical single-GPU scaling. Stock ViT runs $1.82\times$ slower on $32^4$ ($485$ vs.\ $267\,\mathrm{ms}$ neural forward pass), $1.84\times$ slower on $48^4$ ($2.40$ vs.\ $1.30\,\mathrm{s}$), hits a $10\times$ quadratic $O(N^2)$ attention wall on $64^4$, and experienced a chiral-tail stall ($\max r = 1.94\times 10^{-3}$, $14/16$ pass) on $32^4$ at $\kappa=0.1602$ where \texttt{EXP19B} reached $\max r = 1.27\times 10^{-6}$ ($15/16$ below $10^{-6}$ in pure PyTorch, and $16/16$ with $\max r = 9.83\times 10^{-7}$ in the deployed C++/cuBLAS solver).

\subsection{Reduced-Precision Trade-Off and Pinned Upstream \texttt{QUDA} Baselines ($32^4 \to 48^4 \to 64^4$)}

\begin{figure*}[t]
\centering
\includegraphics[width=\textwidth]{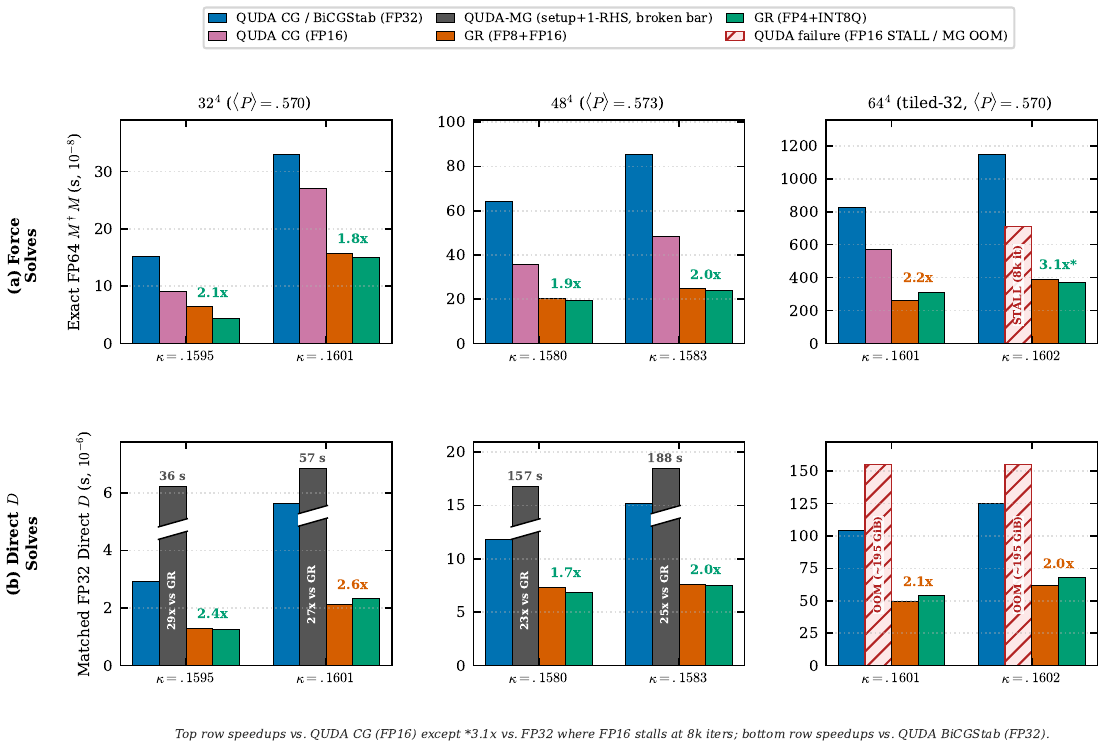}
\caption{Operator- and tolerance-matched solver walltimes (linear seconds per volume) against unmodified upstream \texttt{QUDA} ($1.1.0$, commit \texttt{c8e10c3cb}) on one $128\,\mathrm{GB}$ \texttt{GB10}, across the same six near-critical test points in both rows ($\kappa$ chosen below each background's chiral limit: $\kappa_c^{\mathrm{val}}\approx 0.16035$ on $\langle P\rangle=0.570$ $32^4$ and \texttt{tiled\_32} $64^4$, vs.\ $\kappa_c^{\mathrm{dyn}}\approx 0.15851$ on smoother $\langle P\rangle=0.573$ dynamical $48^4$; Sec.~\ref{sec:mg}). (a)~Top row: exact \texttt{FP64} normal-equation $1$-RHS force solves ($M_{ee}^\dagger M_{ee}$, $\mathrm{tol}=10^{-8}$): \textsc{Gauge-RICE} achieves $1.80\times$--$2.16\times$ over converging \texttt{QUDA EO-CG (FP16)} and $2.20\times$--$3.59\times$ over \texttt{QUDA EO-CG (FP32)}, reaching $3.12\times$ at $64^4, \kappa=0.1602$ where \texttt{QUDA FP16} stalls ($6.2\times 10^{-8}$ after $8{,}000$ iterations). (b)~Bottom row: matched \texttt{FP32} direct-$D$ $1$-RHS walltimes ($\mathrm{tol}=10^{-6}$, including setup): \textsc{Gauge-RICE} outperforms \texttt{QUDA EO-BiCGStab} by $1.73\times$--$2.64\times$ across all six points, cuts $32^4$/$48^4$ setup+solve by $23.0\times$--$29.4\times$ vs.\ \texttt{QUDA-MG} (shown with broken off-scale bars), avoids \texttt{QUDA-MG}'s $\sim 195\,\mathrm{GiB}$ OOM on $64^4$, and shows \texttt{FP8+FP16} beating 4-bit \texttt{FP4+INT8Q} in single-pass $10^{-6}$ solves at $64^4, \kappa=0.1602$.}
\label{fig:scaling}
\end{figure*}

Table~\ref{tab:precision} and Fig.~\ref{fig:scaling} compare \textsc{Gauge-RICE} precision modes directly against clean, unmodified upstream \texttt{QUDA} ($1.1.0$, commit \texttt{c8e10c3cb}) on the same GB10 GPU, gauge configurations, and right-hand sides, strictly separating exact \texttt{FP64} normal-equation force solves ($M_{ee}^\dagger M_{ee} x_e = b_e$, $\mathrm{tol}=10^{-8}$, Part~a) from matched \texttt{FP32} direct Dirac solves ($D x = b$, $\mathrm{tol}=10^{-6}$, Part~b, which includes \texttt{QUDA EO-BiCGStab} alongside classical 2-level \texttt{QUDA-MG}).
Every \texttt{QUDA} precision and inverter runs an untimed kernel warmup before measurement so autotuning overhead never enters any baseline walltime.

\begin{table*}[t]
\centering
\caption{Operator- and tolerance-matched solver and live HMC throughput linked strictly against clean unmodified upstream \texttt{QUDA} ($1.1.0$, commit \texttt{c8e10c3cb}) on a single $128\,\mathrm{GB}$ Blackwell GB10 GPU, separated by exact operator, precision, and tolerance. All \textsc{Gauge-RICE} timings include Tensor-Core neural setup and solve; \texttt{FP8+FP16} denotes \texttt{FP8-U+FP16-S+FP4-P} and \texttt{FP4+INT8Q} denotes hardware 4-bit \texttt{FP4-U+INT8Q-S+FP4-P}. All rows use native dynamical gauge configurations ($32^4$ at $\langle P\rangle=0.5698$, $48^4$ at $\langle P\rangle=0.5729$, and early-thermalization $64^4$ at $\langle P\rangle=0.5495$), except the explicitly tagged $64^4$ (\texttt{tiled\_32}, $\langle P\rangle=0.5698$) rows, which periodically replicate a single $32^4$ configuration $2^4$ times for equilibrated-plaquette systems scaling.}
\label{tab:precision}
\resizebox{\textwidth}{!}{%
\begin{tabular}{@{}lllcccc@{}}
\toprule
Lattice & Operator / Target & Solver / Precision & Setup & Iters & Walltime & Speedup vs.\ Best Working \texttt{QUDA} \\
\midrule
\multicolumn{7}{l}{\textbf{(a) Exact \texttt{FP64} Normal-Equation Solves ($M_{ee}^\dagger M_{ee}$, $\mathrm{tol}=10^{-8}$) \& Live HMC}} \\
\midrule
$32^4$ & $\kappa=0.1560$, $10^{-8}$ & \texttt{QUDA EO-CG} (\texttt{FP16} / \texttt{FP32} / \texttt{FP64}) & --- & $348$ / $348$ / $348$ & $1.88\,\mathrm{s}$ / $3.11\,\mathrm{s}$ / $7.34\,\mathrm{s}$ & $1.00\times$ (\texttt{FP16} ref) \\
$32^4$ & $\kappa=0.1560$, $10^{-8}$ & \textsc{GR} (\texttt{FP8+FP16} / \texttt{FP4+INT8Q}) & $0.24\,\mathrm{s}$ & $34$ / $35$ & $1.82\,\mathrm{s}$ / $\mathbf{1.67\,\mathrm{s}}$ & $1.13\times$ vs.\ \texttt{FP16} ($1.86\times$ \texttt{FP32}) \\
$32^4$ & $\kappa=0.1595$, $10^{-8}$ & \texttt{QUDA EO-CG} (\texttt{FP16} / \texttt{FP32} / \texttt{FP64}) & --- & $1{,}849$ / $1{,}806$ / $1{,}806$ & $9.01\,\mathrm{s}$ / $15.10\,\mathrm{s}$ / $37.10\,\mathrm{s}$ & $1.00\times$ (\texttt{FP16} ref) \\
$32^4$ & $\kappa=0.1595$, $10^{-8}$ & \textsc{GR} (\texttt{FP8+FP16} / \texttt{FP4+INT8Q}) & $0.24\,\mathrm{s}$ & $147$ / $109$ & $6.39\,\mathrm{s}$ / $\mathbf{4.31\,\mathrm{s}}$ & $\mathbf{2.09\times}$ vs.\ \texttt{FP16} ($3.51\times$ \texttt{FP32}) \\
$32^4$ & $\kappa=0.1601$, $10^{-8}$ & \texttt{QUDA EO-CG} (\texttt{FP16} / \texttt{FP32} / \texttt{FP64}) & --- & $5{,}675$ / $3{,}982$ / $3{,}978$ & $27.05\,\mathrm{s}$ / $33.02\,\mathrm{s}$ / $81.49\,\mathrm{s}$ & $1.00\times$ (\texttt{FP16} $+43\%$ iters) \\
$32^4$ & $\kappa=0.1601$, $10^{-8}$ & \textsc{GR} (\texttt{FP8+FP16} / \texttt{FP4+INT8Q}) & $0.24\,\mathrm{s}$ & $359$ / $388$ & $15.78\,\mathrm{s}$ / $\mathbf{15.00\,\mathrm{s}}$ & $\mathbf{1.80\times}$ vs.\ \texttt{FP16} ($2.20\times$ \texttt{FP32}) \\
$32^4$ & Live HMC ($\kappa=0.1560$, eq.) & \texttt{QUDA EO-CG (FP16)} vs.\ \textsc{GR} (\texttt{FP4+INT8Q}) & $0.33\,\mathrm{s}$ & $2{,}835$ vs.\ $319$ & $\mathbf{18.25\,\mathrm{s}}$ vs.\ $20.61\,\mathrm{s}$ & $0.89\times$ (\texttt{QUDA FP16} wins heavy) \\
$32^4$ & Live HMC ($\kappa=0.1595$, mm.$^\dagger$) & \texttt{QUDA EO-CG (FP32)} vs.\ \textsc{GR} (\texttt{FP4+INT8Q}) & $0.33\,\mathrm{s}$ & $6{,}652$ vs.\ $662$ & $58.17\,\mathrm{s}$ vs.\ $\mathbf{32.05\,\mathrm{s}}$ & $\mathbf{1.82\times}$ vs.\ \texttt{FP32} (\texttt{FP16} stalled) \\
\midrule
$48^4$ & $\kappa=0.1580$, $10^{-8}$ & \texttt{QUDA EO-CG} (\texttt{FP16} / \texttt{FP32}) & --- & $1{,}343$ / $1{,}333$ & $35.88\,\mathrm{s}$ / $64.19\,\mathrm{s}$ & $1.00\times$ (\texttt{FP16} ref) \\
$48^4$ & $\kappa=0.1580$, $10^{-8}$ & \textsc{GR} (\texttt{FP8+FP16} / \texttt{FP4+INT8Q}) & $1.93\,\mathrm{s}$ & $70$ / $76$ & $20.59\,\mathrm{s}$ / $\mathbf{19.27\,\mathrm{s}}$ & $\mathbf{1.86\times}$ vs.\ \texttt{FP16} ($3.33\times$ \texttt{FP32}) \\
$48^4$ & $\kappa=0.1583$, $10^{-8}$ & \texttt{QUDA EO-CG} (\texttt{FP16} / \texttt{FP32}) & --- & $1{,}831$ / $1{,}785$ & $48.38\,\mathrm{s}$ / $85.54\,\mathrm{s}$ & $1.00\times$ (\texttt{FP16} ref) \\
$48^4$ & $\kappa=0.1583$, $10^{-8}$ & \textsc{GR} (\texttt{FP8+FP16} / \texttt{FP4+INT8Q}) & $1.92\,\mathrm{s}$ & $87$ / $97$ & $24.93\,\mathrm{s}$ / $\mathbf{23.85\,\mathrm{s}}$ & $\mathbf{2.03\times}$ vs.\ \texttt{FP16} ($3.59\times$ \texttt{FP32}) \\
\midrule
$64^4$ & $\kappa=0.1602$, $P{=}0.5495$ & \texttt{QUDA EO-CG} (\texttt{FP16} / \texttt{FP32}) & --- & $321$ / $321$ & $\mathbf{31.96\,\mathrm{s}}$ / $52.22\,\mathrm{s}$ & $1.00\times$ (early-therm mild $\kappa_{\mathrm{cond}}$) \\
$64^4$ & $\kappa=0.1602$, $P{=}0.5495$ & \textsc{GR} (\texttt{FP8+FP16} / \texttt{FP4+INT8Q}) & $6.23\,\mathrm{s}$ & $31$ / $34$ & $41.17\,\mathrm{s}$ / $32.90\,\mathrm{s}$ & $0.97\times$ vs.\ \texttt{FP16} ($1.59\times$ \texttt{FP32}) \\
$64^4$ (\texttt{tiled\_32}) & $\kappa=0.1601$, $10^{-8}$ & \texttt{QUDA EO-CG} (\texttt{FP16} / \texttt{FP32}) & --- & $6{,}408$ / $5{,}435$ & $570.1\,\mathrm{s}$ / $826.7\,\mathrm{s}$ & $1.00\times$ (\texttt{FP16} $+18\%$ iters) \\
$64^4$ (\texttt{tiled\_32}) & $\kappa=0.1601$, $10^{-8}$ & \textsc{GR} (\texttt{FP8+FP16} / \texttt{FP4+INT8Q}) & $6.18\,\mathrm{s}$ & $292$ / $413$ & $\mathbf{263.8\,\mathrm{s}}$ / $312.9\,\mathrm{s}$ & $\mathbf{2.16\times}$ vs.\ \texttt{FP16} ($3.13\times$ \texttt{FP32}) \\
$64^4$ (\texttt{tiled\_32}) & $\kappa=0.1602$, $10^{-8}$ & \texttt{QUDA EO-CG} (\texttt{FP16} / \texttt{FP32}) & --- & $8{,}000$ / $7{,}562$ & \textsc{Fail} / $1{,}148.7\,\mathrm{s}$ & \texttt{FP16} stalls ($6.2\times 10^{-8}$) \\
$64^4$ (\texttt{tiled\_32}) & $\kappa=0.1602$, $10^{-8}$ & \textsc{GR} (\texttt{FP8+FP16} / \texttt{FP4+INT8Q}) & $6.22\,\mathrm{s}$ & $430$ / $491$ & $391.0\,\mathrm{s}$ / $\mathbf{368.1\,\mathrm{s}}$ & $\mathbf{3.12\times}$ vs.\ \texttt{FP32} (\texttt{FP8}: $2.94\times$) \\
$64^4$ & Live Hasenbusch ($P{\approx}0.55$) & \texttt{QUDA EO-CG (FP32)} vs.\ \textsc{GR} (\texttt{EXP20}) & $6.14\,\mathrm{s}$ & $9{,}348$ vs.\ $1{,}039$ & $38.9$ vs.\ $\mathbf{31.2\,\mathrm{min}}$ & $\mathbf{1.25\times}$ ($9.0\times$ iters; \texttt{MG} OOM) \\
\midrule
\multicolumn{7}{l}{\textbf{(b) Matched \texttt{FP32} Direct Wilson-Dirac Solves ($D x = b$, $\mathrm{tol}=10^{-6}$)}} \\
\midrule
$32^4$ & $\kappa=0.1595$, $10^{-6}$ & \texttt{QUDA EO-BiCGStab} / \texttt{QUDA-MG} & --- / $34.8\,\mathrm{s}$ & $292$ / $20$ & $2.93\,\mathrm{s}$ / $36.29\,\mathrm{s}$ & $1.00\times$ (\texttt{BiCGStab} ref) \\
$32^4$ & $\kappa=0.1595$, $10^{-6}$ & \textsc{GR} (\texttt{FP8+FP16} / \texttt{FP4+INT8Q}) & $0.24\,\mathrm{s}$ & $25$ / $28$ & $1.30\,\mathrm{s}$ / $\mathbf{1.24\,\mathrm{s}}$ & $\mathbf{2.37\times}$ vs.\ \texttt{BiCGStab} ($29.4\times$ \texttt{MG}) \\
$32^4$ & $\kappa=0.1601$, $10^{-6}$ & \texttt{QUDA EO-BiCGStab} / \texttt{QUDA-MG} & --- / $54.8\,\mathrm{s}$ & $573$ / $23$ & $5.63\,\mathrm{s}$ / $56.87\,\mathrm{s}$ & $1.00\times$ (\texttt{BiCGStab} ref) \\
$32^4$ & $\kappa=0.1601$, $10^{-6}$ & \textsc{GR} (\texttt{FP8+FP16} / \texttt{FP4+INT8Q}) & $0.24\,\mathrm{s}$ & $45$ / $59$ & $\mathbf{2.14\,\mathrm{s}}$ / $2.32\,\mathrm{s}$ & $\mathbf{2.64\times}$ vs.\ \texttt{BiCGStab} ($26.6\times$ \texttt{MG}) \\
$48^4$ & $\kappa=0.1580$, $10^{-6}$ & \texttt{QUDA EO-BiCGStab} / \texttt{QUDA-MG} & --- / $149.8\,\mathrm{s}$ & $209$ / $19$ & $11.80\,\mathrm{s}$ / $156.6\,\mathrm{s}$ & $1.00\times$ (\texttt{MG} $58.9\,\mathrm{GiB}$) \\
$48^4$ & $\kappa=0.1580$, $10^{-6}$ & \textsc{GR} (\texttt{FP8+FP16} / \texttt{FP4+INT8Q}) & $1.99\,\mathrm{s}$ & $21$ / $22$ & $7.36\,\mathrm{s}$ / $\mathbf{6.81\,\mathrm{s}}$ & $\mathbf{1.73\times}$ vs.\ \texttt{BiCGStab} ($23.0\times$ \texttt{MG}) \\
$48^4$ & $\kappa=0.1583$, $10^{-6}$ & \texttt{QUDA EO-BiCGStab} / \texttt{QUDA-MG} & --- / $180.4\,\mathrm{s}$ & $272$ / $20$ & $15.18\,\mathrm{s}$ / $187.8\,\mathrm{s}$ & $1.00\times$ (\texttt{MG} $58.8\,\mathrm{GiB}$) \\
$48^4$ & $\kappa=0.1583$, $10^{-6}$ & \textsc{GR} (\texttt{FP8+FP16} / \texttt{FP4+INT8Q}) & $1.99\,\mathrm{s}$ & $22$ / $25$ & $7.62\,\mathrm{s}$ / $\mathbf{7.45\,\mathrm{s}}$ & $\mathbf{2.04\times}$ vs.\ \texttt{BiCGStab} ($25.2\times$ \texttt{MG}) \\
$64^4$ & $\kappa=0.1602$, $P{=}0.5495$ & \texttt{QUDA EO-BiCGStab} vs.\ \textsc{GR} (\texttt{FP4+INT8Q}) & $6.30\,\mathrm{s}$ & $65$ vs.\ $10$ & $\mathbf{12.50\,\mathrm{s}}$ vs.\ $13.49\,\mathrm{s}$ & $0.93\times$ (setup crossover) \\
$64^4$ (\texttt{tiled\_32}) & $\kappa=0.1601$, $10^{-6}$ & \texttt{QUDA EO-BiCGStab} / \texttt{QUDA-MG} & --- / \textsc{OOM} & $596$ / --- & $103.95\,\mathrm{s}$ / \textsc{OOM} & $1.00\times$ (\texttt{MG} $\sim 195\,\mathrm{GiB}$) \\
$64^4$ (\texttt{tiled\_32}) & $\kappa=0.1601$, $10^{-6}$ & \textsc{GR} (\texttt{FP8+FP16} / \texttt{FP4+INT8Q}) & $6.25\,\mathrm{s}$ & $50$ / $68$ & $\mathbf{49.35\,\mathrm{s}}$ / $54.16\,\mathrm{s}$ & $\mathbf{2.11\times}$ vs.\ \texttt{BiCGStab} \\
$64^4$ (\texttt{tiled\_32}) & $\kappa=0.1602$, $10^{-6}$ & \texttt{QUDA EO-BiCGStab} vs.\ \textsc{GR} (\texttt{FP8} / \texttt{FP4}) & $6.25\,\mathrm{s}$ & $720$ vs.\ $65$ / $87$ & $125.07\,\mathrm{s}$ vs.\ $\mathbf{62.13}$ / $67.75\,\mathrm{s}$ & $\mathbf{2.01\times}$ (\texttt{FP8} beats \texttt{FP4}) \\
\bottomrule
\multicolumn{7}{l}{\footnotesize $^\dagger$Quenched-mismatch $32^4$ MD trajectory ($\kappa_{\mathrm{sea}}=0.1560 \to \kappa=0.1595$, $\Delta H=9.4\times 10^7$, $\mathrm{rms}(\delta U)=3.83\times 10^{-8}$, $|\Delta H_{\mathrm{rt}}|=2.04\times 10^{-2}$). The $0.33\,\mathrm{s}$ setup on the two $32^4$ Live HMC rows reflects pre-\texttt{EXP20} \texttt{FP32} feature extraction ($0.24\,\mathrm{s}$ post-\texttt{EXP20}).}
\end{tabular}%
}
\end{table*}

Separating exact normal-equation solves from direct solves reveals clear physical and numerical boundaries, including regimes where classical unpreconditioned solvers match or beat neural multigrid.
In heavy-mass or mildly conditioned regimes ($32^4$ equilibrium live HMC at $\kappa = 0.1560$, where \texttt{QUDA EO-CG (FP16)} finishes in $18.25\,\mathrm{s}$ vs.\ $20.61\,\mathrm{s}$ for \textsc{Gauge-RICE}, and early-thermalization $64^4$ at $\langle P \rangle = 0.5495$, where \texttt{QUDA EO-CG} needs only $321$ iterations and \texttt{QUDA EO-BiCGStab} finishes in $12.50\,\mathrm{s}$ vs.\ $13.49\,\mathrm{s}$), setup overhead is comparable to the Krylov solve and unpreconditioned \texttt{QUDA} matches or wins.
Once the quark mass becomes light on equilibrated backgrounds, however, \textsc{Gauge-RICE} yields consistent walltime speedups across every lattice volume and both operators.
On $32^4$, exact \texttt{FP64} normal-equation solves in \texttt{FP4+INT8Q} beat converging \texttt{QUDA EO-CG (FP16)} by $2.09\times$ at $\kappa=0.1595$ ($3.51\times$ vs.\ \texttt{FP32}, $8.62\times$ vs.\ \texttt{FP64}) and $1.80\times$ at $\kappa=0.1601$ ($2.20\times$ vs.\ \texttt{FP32}, where \texttt{QUDA FP16} already incurs $+43\%$ extra iterations: $5{,}675$ vs.\ $3{,}982$), while matched \texttt{FP32} direct solves beat \texttt{QUDA EO-BiCGStab} by $2.37\times$--$2.64\times$ ($26.6\times$--$29.4\times$ faster than single-RHS \texttt{QUDA-MG}).
On thermalized $48^4$ ($\langle P \rangle = 0.5729$), zero-shot $32^4$ weights cut \texttt{QUDA-MG} setup by $75\times$--$91\times$ ($1.99\,\mathrm{s}$ vs.\ $149.8$--$180.4\,\mathrm{s}$), outperform \texttt{QUDA EO-CG (FP16)} by $1.86\times$--$2.03\times$ ($3.33\times$--$3.59\times$ vs.\ \texttt{FP32}) in exact \texttt{FP64} $M_{ee}^\dagger M_{ee}$, and beat \texttt{QUDA EO-BiCGStab} by $1.73\times$--$2.04\times$ ($23.0\times$--$25.2\times$ vs.\ single-RHS \texttt{QUDA-MG}) in matched \texttt{FP32} direct solves.
On explicitly tagged \texttt{tiled\_32} $64^4$ ($\langle P \rangle = 0.5698$), \texttt{QUDA EO-CG (FP16)} stalls at $\kappa = 0.1602$ ($6.22\times 10^{-8}$ after $8{,}000$ iterations), where \textsc{Gauge-RICE} achieves $3.12\times$ (\texttt{FP4+INT8Q}, $368.1\,\mathrm{s}$) and $2.94\times$ (\texttt{FP8+FP16}, $391.0\,\mathrm{s}$) over the fastest converging \texttt{QUDA} baseline (\texttt{FP32}, $1{,}148.7\,\mathrm{s}$), while matched \texttt{FP32} direct solves achieve $2.01\times$--$2.11\times$ over \texttt{QUDA EO-BiCGStab}.
(Across two independent full-suite runs, every \texttt{QUDA} baseline repeated identically in iteration count and within $< 1\%$ walltime.)

Comparing 8-bit and 4-bit V-cycle storage highlights an informative precision-vs.-tolerance trade-off.
Inside exact \texttt{FP64} outer defect correction (Part~a), each inner solve targets only $\mathrm{tol}_{\mathrm{inner}} \sim 10^{-4}$, so 4-bit \texttt{FP4+INT8Q} inflates total iterations modestly ($+8\%$--$14\%$: e.g., $491$ vs.\ $430$ at $64^4, \kappa=0.1602$) while cutting time per iteration by $\sim 18.6\%$ ($0.688$ vs.\ $0.845\,\mathrm{s/it}$ on $64^4$), making \texttt{FP4+INT8Q} faster than \texttt{FP8+FP16} on almost every exact \texttt{FP64} force solve (except when \texttt{FP8+FP16} avoids an extra inner pass, as at $64^4, \kappa=0.1601$, $263.8$ vs.\ $312.9\,\mathrm{s}$), and $1.27\times$--$1.34\times$ faster than \texttt{GR FP16-all} on $32^4$.
In single-pass \texttt{FP32} direct solves pushed all the way to $10^{-6}$ (Part~b), however, 4-bit quantization noise near the chiral limit inflates iterations more steeply ($59$ vs.\ $45$ at $32^4, \kappa=0.1601$; $87$ vs.\ $65$ at $64^4, \kappa=0.1602$, and up to $119$ vs.\ $61$ under compound \texttt{EXP20} \texttt{FP16}-feature rounding), making \texttt{FP8+FP16} consistently faster for single-pass near-critical direct solves.
For live $32^4$ HMC trajectories (\texttt{EXP18}), we separate equilibrium $\kappa=0.1560$ reversibility ($\mathrm{rms}(\delta U)=9.04\times 10^{-11}$, $|\Delta H_{\mathrm{rt}}|=2.37\times 10^{-5}$, where \texttt{QUDA FP16} runs faster at $18.25$ vs.\ $20.61\,\mathrm{s}$) from the quenched-mismatch $\kappa=0.1595$ timing benchmark ($32.05$ vs.\ $58.17\,\mathrm{s} = 1.82\times$ over \texttt{QUDA FP32} while \texttt{QUDA FP16} stalled, with $\Delta H = 9.4\times 10^7$, $\mathrm{rms}(\delta U) = 3.83\times 10^{-8}$, and $|\Delta H_{\mathrm{rt}}| = 2.04\times 10^{-2}$).

\subsection{Live Zero-Shot $48^4$ Dynamical 2-Chain Thermalization and Hadron Spectroscopy}

\begin{figure*}[t]
\centering
\includegraphics[width=\textwidth]{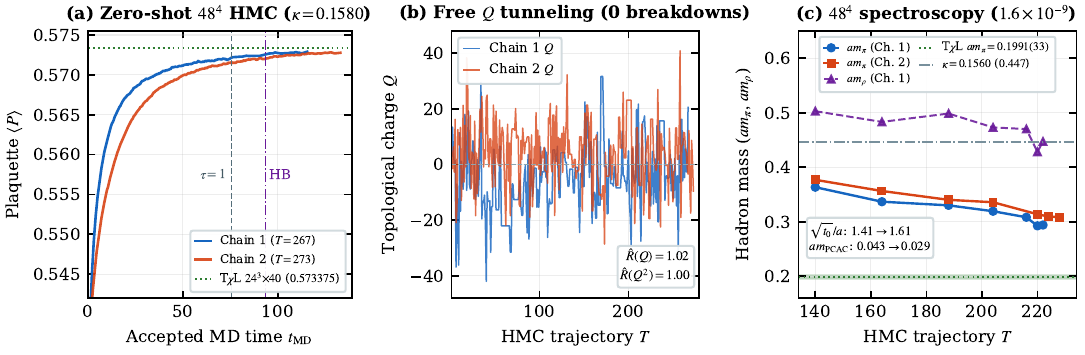}
\caption{Live zero-shot $48^4$ ($5.31\,\mathrm{M}$ sites) dynamical $N_f=2$ Wilson HMC ($\beta=5.60, \kappa_{\mathrm{sea}}=\kappa_{\mathrm{val}}=0.1580$) using $32^4$-trained \textsc{Gauge-RICE} weights (\texttt{EXP19B}) on one $128\,\mathrm{GB}$ GB10 workstation ($\sim 64\,\mathrm{GiB}$ combined peak RAM, $27{,}504$ exact \texttt{FP64} solves, $0$ breakdowns). (a) Plaquette relaxation vs.\ accepted MD time ($t_{\mathrm{MD}} = 115.5, 133.0$) for two independent chains ($T=267$ and $T=273$) approaching T$\chi$L $24^3 \times 40$ equilibrium ($0.573375(16)$~\cite{orth2005}), marking the transitions to unit-length trajectories ($\tau=1$) and two-level Hasenbusch preconditioning (HB, $\kappa_{\mathrm{hb}}=0.1560$, $85.2\%$ acceptance). (b) Unhindered topological charge tunneling across $Q \in [-42, +41]$ ($\hat{R}(Q)=1.02$, $\hat{R}(Q^2)=1.00$). (c) Exact $48^4$ \textsc{Gauge-RICE} (\texttt{FP16-P}) hadron spectroscopy (propagator parity $1.59\times 10^{-9}$ vs.\ \texttt{QUDA}, $10.6\times$ fewer iterations) and Wilson flow across $14$ configurations ($T=140$--$228$), tracking $a m_\pi$ ($0.377 \to 0.292$), $a m_\rho$ ($0.532 \to 0.447$), $a m_{\mathrm{PCAC}}$ ($0.043 \to 0.029$), and $\sqrt{t_0}/a$ ($1.41 \to 1.61$) monotonically toward T$\chi$L equilibrium.}
\label{fig:hmc48}
\end{figure*}

To test exact \texttt{FP64}-refined dynamical sampling under simultaneous volume transfer ($32^4 \to 48^4$) and sea-quark-mass transfer ($\kappa_{\mathrm{sea}} = 0.1560 \to 0.1580$), we deploy the $32^4$-trained \texttt{EXP19B} weights zero-shot in live $N_f = 2$ unimproved Wilson HMC on $48^4$ at $\beta = 5.60, \kappa_{\mathrm{sea}} = \kappa_{\mathrm{val}} = 0.1580$ (the canonical T$\chi$L benchmark point~\cite{orth2005}, below $\kappa_c^{\mathrm{dyn}}(\beta=5.60) \approx 0.15851$~\cite{eicker1999}).
Using our \texttt{EXP20} low-memory mode and \texttt{FP8+FP16} V-cycle inside exact \texttt{FP64} defect correction, two independent $48^4$ Markov chains started from separate disordered initializations below equilibrium (\texttt{chain-below-1} from cold+heatbath $\beta_{\mathrm{init}}=5.50$, $P_0=0.5197$; \texttt{chain-hot-1} from hot+heatbath $\beta_{\mathrm{init}}=5.65$, $P_0=0.5288$) run concurrently on a single $128\,\mathrm{GB}$ GB10 Spark at $\sim 64\,\mathrm{GiB}$ combined peak RAM ($\sim 32\,\mathrm{GiB}$ per chain; Fig.~\ref{fig:hmc48}).

Across $540$ combined dynamical $48^4$ trajectories ($267$ on \texttt{chain-below-1}, $273$ on \texttt{chain-hot-1}, reaching accepted MD times $t_{\mathrm{MD}} = 115.5$ and $133.0$; $27{,}504$ cumulative exact \texttt{FP64} solves at $10^{-8}/10^{-10}$), \textsc{Gauge-RICE} records zero solver breakdowns, $\max r \le 1.00\times 10^{-8}$, and $\mathrm{SU}(3)$ unitarity error $\le 1.06\times 10^{-13}$.
Increasing integration resolution to $n_{\mathrm{steps}}=26$ ($\tau=0.50$, $\delta\tau=0.0192$) restored acceptance to $32/34$ ($94.1\%$), and extending to unit-length trajectories ($\tau=1.00$) with two-level Hasenbusch mass preconditioning~\cite{hasenbusch2001} ($\kappa_{\mathrm{hb}}=0.1560$, $20\times 1\times 4$ nested Omelyan, $123$ exact solves/traj) eliminated single-pseudofermion light-quark force spikes and maintained $46/54$ ($85.2\%$) acceptance ($|\Delta H| \le 1.27$, $\langle \Delta H \rangle = +0.15 / +0.06$) while driving the plaquette smoothly upward from $0.5725 \to 0.5729$ (reaching $0.57290$ and $0.57277$, with split-$\hat{R}(P) = 1.55$ confirming ongoing relaxation).
Topological charge tunnels freely across $Q \in [-42, +41]$ with Hasenbusch-window split-$\hat{R}(Q) = 1.02$, $\hat{R}(Q^2) = 1.00$, and wave-1 Fourier $\hat{R}(w_1) = 0.99$ ($\tau_{\mathrm{int}}(Q) = 0.81$ trajectories over the $\tau=1.0$ segment).

Integrating our \textsc{Gauge-RICE} preconditioning module directly into our \texttt{QUDA} hadron spectroscopy driver passes exact quark-propagator parity (in \texttt{QUDA}'s DeGrand-Rossi chiral $\gamma$-matrix basis) on $48^4$ ($63.7\,\mathrm{M}$ degrees of freedom, $\mathrm{tol}=10^{-10}$). Specifically, \textsc{Gauge-RICE} (\texttt{FP8-U+FP16-S+FP16-P}) converges in $29$ iterations ($r = 4.58\times 10^{-11}$) versus $308$ iterations for \texttt{QUDA} BiCGStab ($r = 8.46\times 10^{-11}$), a $10.6\times$ iteration reduction with relative propagator difference $1.585\times 10^{-9}$ (and our pinned-upstream \texttt{QUDA} Suite~C check independently verifies \texttt{FP8-U+FP16-S+FP4-P} parity at $2.39\times 10^{-9}$, $50$ vs.\ $381$ iterations, $16.23$ vs.\ $48.63\,\mathrm{s}$, a $3.00\times$ walltime speedup).
Measuring $Z_4$ random-wall meson correlators ($12$ exact inversions per configuration, mean $97.7\,\mathrm{s}$ per $12$-RHS propagator, $168$ exact solves, $0$ breakdowns) and \texttt{QUDA} Wilson gradient flow ($t_0$~\cite{luscher2010flow} and $w_0$~\cite{borsanyi2012w0}) across $14$ interleaved $48^4$ configurations ($T = 140$--$228$) provides a direct spectroscopic thermalization thermometer [Fig.~\ref{fig:hmc48}(c) and Table~\ref{tab:spectroscopy}].
Along the relaxation curve, $\langle P \rangle$ rises from $0.57101 \to 0.57229$, $a m_\pi$ drops monotonically from $0.377 \to 0.292$ (at $T = 220$; $0.2940$ at $T = 222$; $0.3031(37)$ on the late six $\tau=1.0$ configurations), $a m_\rho$ drops from $0.532 \to 0.447$ ($0.461(10)$), $a m_{\mathrm{PCAC}}$ drops from $0.0426 \to 0.0287$ ($0.0305(6)$), and Wilson-flow $\sqrt{t_0}/a$ rises from $1.415 \to 1.614$ ($1.583(10)$; $w_0/a = 1.576(12)$).
While short $\tau=0.50$ trajectories briefly gave an apparent local plateau near $\langle P \rangle = 0.57196$ ($\hat{R}(P) = 0.965$ over $14$ trajectories/chain), extending to $\tau=1.00$ and tracking $a m_\pi(T)$ directly reveals that both chains are still relaxing smoothly toward T$\chi$L's $24^3 \times 40$ equilibrium ($\langle P \rangle = 0.573375(16)$, $a m_\pi = 0.1991(33)$~\cite{orth2005}), illustrating both the genuine autocorrelation scale of $48^4$ chiral HMC and the value of spectroscopic thermalization checks.

\begin{table*}[t]
\centering
\caption{Dynamical $N_f=2$ Wilson ($\beta=5.60$) spectroscopy and Wilson-flow ($t_0$~\cite{luscher2010flow}, $w_0$~\cite{borsanyi2012w0}) validation against published SESAM ($16^3 \times 32$~\cite{eicker1999}; re-analysis in Ref.~\cite{orth2005}) and T$\chi$L ($24^3 \times 40$, antiperiodic temporal fermion BCs~\cite{orth2005}) benchmarks. Our periodic $32^4$ reference ensemble ($N=120$, equilibrated, generated with \texttt{QUDA} to validate our HMC and spectroscopy drivers and supply training configurations) matches Ref.~\cite{orth2005}'s re-analysis to $< 0.1\sigma$; our periodic $48^4$ ensemble is generated zero-shot with \textsc{Gauge-RICE} (late $\tau=1.0$ window, $N=6$ configs, still relaxing toward T$\chi$L equilibrium).}
\label{tab:spectroscopy}
\begin{tabular}{@{}lcccc@{}}
\toprule
Ensemble ($\beta=5.60$) & Observable & This Work & Published & Ref. \\
\midrule
$32^4, \kappa=0.1560$ & $a m_\pi$ & $0.44685(74)$ & $0.4452^{+32}_{-29}$ / $0.4469(23)$ & \cite{eicker1999,orth2005} \\
$32^4, \kappa=0.1560$ & $a m_\rho$ & $0.5366(14)$ & $0.5345^{+54}_{-49}$ / $0.5365(36)$ & \cite{eicker1999,orth2005} \\
$32^4, \kappa=0.1560$ & $\sqrt{t_0}/a$ / $w_0/a$ & $1.614(3)$ / $1.656(3)$ & --- & --- \\
\midrule
$48^4, \kappa=0.1580$ & $\langle P \rangle$ (late HB $\tau=1$) & $0.5725 \to 0.5729$ ($\hat{R}(P)=1.55$) & $0.573375(16)$ & \cite{orth2005} \\
$48^4, \kappa=0.1580$ & $\hat{R}(Q)$ / $\hat{R}(Q^2)$ / $\hat{R}(w_1)$ & $1.02$ / $1.00$ / $0.99$ & --- & --- \\
$48^4, \kappa=0.1580$ & $a m_\pi$ (late $\tau=1$) & $0.3031(37)$ ($0.292$ at $T{=}220$) & $0.1991(33)$ & \cite{orth2005} \\
$48^4, \kappa=0.1580$ & $a m_\rho$ (late $\tau=1$) & $0.461(10)$ ($0.447$ at $T{=}222$) & $0.3519(86)$ & \cite{orth2005} \\
$48^4, \kappa=0.1580$ & $a m_{\mathrm{PCAC}}$ / $\sqrt{t_0}/a$ & $0.0305(6)$ / $1.583(10)$ & --- & --- \\
\bottomrule
\end{tabular}
\end{table*}

\begin{figure*}[t]
\centering
\includegraphics[width=\textwidth]{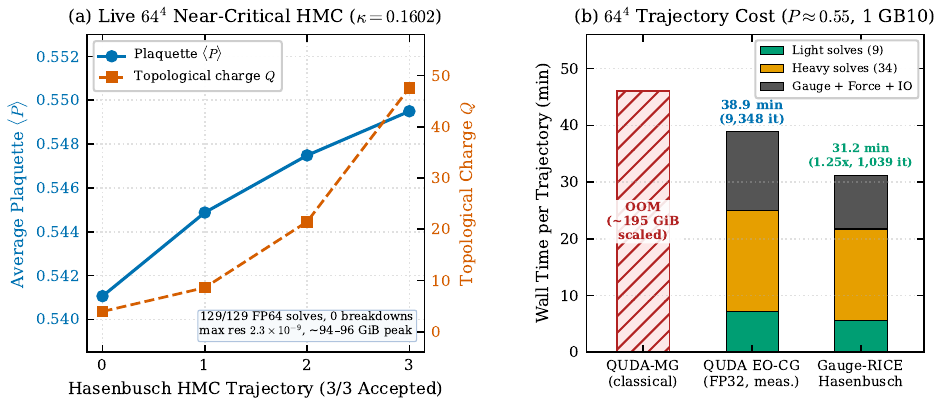}
\caption{Live single-GPU $64^4$ ($16.78\,\mathrm{M}$ sites) near-critical ($\kappa=0.1602$) two-level Hasenbusch HMC stress test on one $128\,\mathrm{GB}$ \texttt{GB10} workstation. (a) Plaquette $\langle P \rangle = 0.541 \to 0.550$ and topological charge $Q$ across three early-thermalization trajectories (downhill relaxation $\Delta H \in \{-14.0, -9.4, -7.4\}$, $129/129$ exact \texttt{FP64} solves, $0$ breakdowns, $\max r = 2.32\times 10^{-9}$, $\sim 94$--$96\,\mathrm{GiB}$ peak RAM). (b) Directly measured steady-state trajectory cost breakdown on the same early-thermalization ($P \approx 0.55$) Hasenbusch schedule: \textsc{Gauge-RICE} ($31.2\,\mathrm{min/traj}$, $1{,}039$ iters) runs $1.25\times$ faster than unmodified \texttt{QUDA EO-CG} (\texttt{FP32}, $38.9\,\mathrm{min/traj}$, $9{,}348$ iters, $9.0\times$ fewer iterations), whereas classical \texttt{QUDA-MG} requires $\sim 195\,\mathrm{GiB}$ (volume-scaled from $48^4$, OOM).}
\label{fig:hmc64}
\end{figure*}

\subsection{Live Single-GPU $64^4$ Near-Critical ($\kappa=0.1602$) Hasenbusch HMC Stress Test}

To test single-GPU unified-memory capacity, Hasenbusch integration, and near-critical solver stability at $16\times$ the training volume (Sec.~\ref{sec:mg}), we ran live two-level Hasenbusch-preconditioned~\cite{hasenbusch2001} HMC on $64^4$ ($16{,}777{,}216$ sites) at $\kappa = 0.1602$ with intermediate mass parameter $\kappa_{\mathrm{hb}} = 0.1580$ ($\tau = 0.25$, $4 \times 2 \times 4$ nested Omelyan integrator, $43$ exact \texttt{FP64} Dirac solves per trajectory) on early-thermalization ($\langle P \rangle = 0.541 \to 0.550$) backgrounds.
Classical \texttt{QUDA-MG} exceeds the $128\,\mathrm{GB}$ unified memory ($\sim 195\,\mathrm{GiB}$ volume-scaled from $48^4$).
For a matched control on the same early-thermalization background ($P = 0.5495 \to 0.5511$, $\Delta H = -5.9$), a single trajectory of unpreconditioned \texttt{QUDA EO-CG} (\texttt{FP32} sloppy, exact \texttt{FP64} outer) took $38.9\,\mathrm{min/traj}$ ($2{,}334.1\,\mathrm{s}$, $9{,}348$ CG iterations, $\max = 375$ iters/solve, $\sim 83.4\,\mathrm{GiB}$ peak RAM) because the lower plaquette is roughly an order of magnitude better conditioned than equilibrated $P = 0.570$ backgrounds ($7{,}562$ CG iterations for a single solve in Table~\ref{tab:precision}).
With \textsc{Gauge-RICE} (\texttt{EXP19B}) and our \texttt{EXP20} unified-memory optimizations, three consecutive Hasenbusch trajectories were accepted ($3/3$, downhill early-thermalization relaxation $\Delta H \in \{-14.0, -9.4, -7.4\}$, $129$ exact solves, $0$ breakdowns, $\max r \in [2.01\times 10^{-9}, 2.32\times 10^{-9}]$, $\mathrm{err}_{\mathrm{SU(3)}} \le 9.33\times 10^{-15}$) in both \texttt{FP4+INT8Q} (Trajectory~1, $\sim 94\,\mathrm{GiB}$ peak RAM) and \texttt{FP8+FP16} (Trajectories~2--3, $\sim 96\,\mathrm{GiB}$ peak RAM), reaching a steady-state post-tunecache walltime of $31.2\,\mathrm{min/traj}$ ($1{,}039$ iterations), a directly measured $1.25\times$ walltime speedup and $9.0\times$ iteration reduction over \texttt{QUDA EO-CG} even in this mildly conditioned early-thermalization regime (Fig.~\ref{fig:hmc64}).

\section{Conclusions}
\label{sec:discussion}

Adaptive multigrid preconditions four-dimensional Wilson-Dirac inversions by separating high-frequency fine-grid smoothing from coarse-grid deflation of long-wavelength infrared quark modes.
By substantially compressing the preconditioned condition number across lattice volumes, it suppresses critical slowing down near the chiral limit and makes the V-cycle tolerant of reduced-precision arithmetic inside exact double-precision outer refinement.
On modern GPUs whose peak performance resides in dense, reduced-precision Tensor Cores, however, single-RHS inversions remain memory-bandwidth bound.
Classical adaptive multigrid (\texttt{QUDA-MG}) also incurs a large per-configuration iterative setup cost and an $O(V)$ memory footprint scaling to $\sim 195\,\mathrm{GiB}$ on $64^4$, exceeding the $128\,\mathrm{GB}$ unified memory of a single workstation.

Building on emerging neural operator-learning surrogates for lattice gauge theory, we constructed a self-supervised neural surrogate dedicated to the multigrid prolongator $P$, trained strictly without labeled target solutions via a near-null-space infrared projection objective.
Because training requires only inexpensive $32^4$ configurations at heavy sea-quark mass ($\kappa_{\mathrm{sea}} = 0.1560$) and the resulting weights are reused zero-shot on $48^4$ and $64^4$ lattices at lighter quark masses ($\kappa = 0.1580$--$0.1602$), the base training cost stays small compared to the target production ensembles.
To run unmodified dense Transformer and FlashAttention kernels without sacrificing exact local $\SU(3)$ symmetry, we isolated gauge covariance at the $4^4$-block boundary via $O(N)$ \texttt{Polar-APE6} spanning-tree parallel transport (\textsc{Gauge-RICE}), rather than writing bespoke fine-grid gauge-equivariant kernels.
This boundary canonicalization allows standard dense Transformer blocks (an Isotropic 4D Axial ViT paired with a \texttt{FiLM} fine-site decoder and sub-Nyquist four-dimensional physical-scale toroidal RoPE adapted from subsurface geophysics) to execute directly on \texttt{BF16} Tensor Cores on the $256\times$-smaller coarse lattice before covariant de-tokenization and differentiable Newton-Schulz polar orthonormalization.
Embedding the resulting two-level exact Galerkin V-cycle inside exact \texttt{FP64} unmodified upstream \texttt{QUDA} outer iterative refinement, fermion forces, and Metropolis acceptance allows its bandwidth-bound operators to use Blackwell \texttt{FP8} and hardware 4-bit \texttt{FP4} (\texttt{E2M1}) storage while preserving double-precision solver accuracy and symplectic HMC reversibility.
On the $128\,\mathrm{GB}$ Blackwell \texttt{GB10} reference architecture, this reduced-precision hierarchy compressed the V-cycle working set by $3.2\times$, improving solve throughput directly, and paired with five unified-memory optimizations (\texttt{EXP20}, reclaiming $52.3\,\mathrm{GiB}$ on $64^4$ with zero iteration loss in \texttt{FP8+FP16}) cut peak memory enough to fit live $64^4$ HMC on a single workstation.

Across $32^4$, $48^4$, and $64^4$ lattices linked against clean unmodified upstream \texttt{QUDA} ($1.1.0$, commit \texttt{c8e10c3cb}), our measurements verify local $\SU(3)$ equivariance to $2.22\times 10^{-15}$ in \texttt{FP64} and $1.91\times 10^{-6}$ in \texttt{FP32} ($3.56\times 10^{-3}$ in deployed \texttt{BF16} cuBLAS, unbiased under outer \texttt{FP64} refinement), $48^4$ quark-propagator parity of $1.59\times 10^{-9}$ (\texttt{FP16-P}, $10.6\times$ fewer iterations) and $2.39\times 10^{-9}$ (\texttt{FP4-P}, $7.6\times$ fewer iterations, $3.00\times$ walltime speedup) against \texttt{QUDA} BiCGStab, and equilibrium $32^4$ symplectic HMC reversibility of $\mathrm{rms}(\delta U) = 9.04\times 10^{-11}$ even under 4-bit \texttt{FP4+INT8Q} V-cycles.
In a parameter-matched pure-PyTorch ablation (disabling custom CUDA fine-decoder extensions on both models), the two physics bridges (\textsc{Gauge-RICE} and 4D physical-scale RoPE) retain $\sim 95\%$ of the iteration efficiency even on a generic stock ViT, whereas the Isotropic 4D Axial ViT and \texttt{FiLM} decoder deliver $1.82\times$ ($32^4$) and $1.84\times$ ($48^4$) faster forward execution, avoid Stock ViT's chiral-tail stall, and maintain $O(N L_b)$ scaling to $64^4$.
On Blackwell \texttt{GB10}, Tensor-Core prolongator setup is $75\times$--$91\times$ faster than classical \texttt{QUDA-MG} on thermalized $48^4$ ($1.99\,\mathrm{s}$ vs.\ $149.8$--$180.4\,\mathrm{s}$).
In light-quark exact \texttt{FP64} normal-equation inversions ($M_{ee}^\dagger M_{ee}$, $10^{-8}$), \textsc{Gauge-RICE} runs $1.80\times$--$2.16\times$ faster than converging \texttt{QUDA EO-CG (FP16)} and $2.20\times$--$3.59\times$ faster than \texttt{QUDA EO-CG (FP32)} across $32^4$, thermalized $48^4$, and tagged \texttt{tiled\_32} $64^4$ (reaching $3.12\times$ at $64^4, \kappa = 0.1602$ where \texttt{QUDA FP16} stalls), while matched \texttt{FP32} direct solves run $1.73\times$--$2.64\times$ faster than \texttt{QUDA EO-BiCGStab} ($23.0\times$--$29.4\times$ faster than single-RHS \texttt{QUDA-MG}).
At the same time, our benchmarks map clear scope boundaries where unpreconditioned \texttt{QUDA} matches or wins (heavy-mass $\kappa = 0.1560$ live HMC and mildly conditioned early-thermalization $64^4$ solves) and where \texttt{FP8+FP16} outperforms 4-bit \texttt{FP4+INT8Q} in single-pass $10^{-6}$ direct solves near the chiral limit.
Finally, $32^4$-trained weights transfer zero-shot across a $16\times$ volume jump and shifted sea-quark masses, supporting concurrent two-chain $48^4$ dynamical HMC thermalization ($540$ trajectories, $27{,}504$ exact solves, $0$ breakdowns, $\sim 64\,\mathrm{GiB}$ combined peak RAM) and live single-GPU $64^4$ near-critical Hasenbusch HMC ($1.25\times$ faster than \texttt{QUDA EO-CG} even on early-thermalization backgrounds, $\sim 94$--$96\,\mathrm{GiB}$ peak RAM) on a single $128\,\mathrm{GB}$ workstation.

This study is limited to single-GPU unified-memory scaling on one \texttt{GB10} superchip and a single bare coupling $\beta = 5.60$ (fixed lattice spacing $a$ with varying box size $L$). Neither distributed multi-GPU scaling across rack-scale Blackwell (\texttt{GB200 NVL72}) systems nor transfer across multiple bare couplings has been tested.
Extending physical-scale RoPE to scale with the lattice spacing $a(\beta)$ for interpolation across multiple $\beta$ values, testing alternative spanning-tree tokenizers (such as center-rooted shortest-path trees or hypercubic-averaged parallel transport), implementing 16-element \texttt{E4M3} micro-block scaling inside the 4-bit V-cycle, and incorporating improved Clover/SLIC fermion actions for $N_f = 2+1$ ensembles remain subjects for future work.

\section*{Conflicts of Interest}

The author declares no competing financial interests.

\section*{AI Use Disclosure}

The author used generative AI coding and research assistants (Google Antigravity CLI v1.6.4 powered by Gemini~4~Neon, \texttt{gemini-4-neon}) to assist with C++/CUDA/Python software implementation, automated benchmark and verification scripting, deterministic \texttt{matplotlib} figure generation from raw JSON outputs, manuscript drafting and editing, and citation/claim cross-checking.
All scientific hypotheses, gauge-equivariant architectural designs, and experimental protocols were formulated and directed by the author, who takes full responsibility for the accuracy, integrity, and originality of this work.
Every code path and quantitative claim reported in this manuscript was independently verified by direct execution against unmodified upstream \texttt{QUDA} ($1.1.0$, commit \texttt{c8e10c3cb}) through automated exact-\texttt{FP64} physics gates, repeated end-to-end benchmark runs, and an automated manuscript consistency linter.

\section*{Data Availability}

The source code, trained model weights, raw JSON benchmark receipts, and automated reproducibility test suite supporting the findings of this article are openly available at \url{https://github.com/SparkFusion-Labs/gauge-rice}.
Multi-gigabyte binary $48^4$ and $64^4$ gauge configurations generated during live HMC runs are available from the author upon reasonable request.

\appendix

\section{Implementation, Unified-Memory Optimizations, and Training Hyperparameters}
\label{app:impl}

\subsection{Unified-Memory Co-Design Breakdown (\texttt{EXP20})}

Table~\ref{tab:memdiet} summarizes the buffer optimizations that reclaimed $\sim 52.3\,\mathrm{GiB}$ on $64^4$ ($16.78\,\mathrm{M}$ sites) while cutting setup time by $18.4\%$ on $32^4$ ($284.9 \to 232.5\,\mathrm{ms}$) and $10.9\%$ on $64^4$ ($6.89 \to 6.14\,\mathrm{s}$) with zero iteration loss in \texttt{FP8+FP16} ($61$ vs.\ $61$ iterations at $64^4, \kappa=0.1602$; single-pass $10^{-6}$ 4-bit iterations rise from $82$ to $119$ under compound \texttt{FP16}-feature rounding).

\begin{table}[b]
\centering
\caption{Unified-memory buffer optimizations (\texttt{EXP20}) on $64^4$ ($V = 16.78\,\mathrm{M}$ sites; zero iteration penalty in \texttt{FP8+FP16}).}
\label{tab:memdiet}
\resizebox{\columnwidth}{!}{%
\begin{tabular}{@{}lc@{}}
\toprule
Optimization & $64^4$ RAM Saved \\
\midrule
\texttt{FP16} \texttt{Polar-APE6} feature tensors ($M_r, M_i$) & $8.5\,\mathrm{GiB}$ \\
Release MG solve scratch before \texttt{QUDA} force/drift & $23.3\,\mathrm{GiB}$ \\
Scoped temporary \texttt{QUDA} gauge fields & $9.0\,\mathrm{GiB}$ \\
Disk-backed Metropolis backup (\texttt{POSIX\_FADV\_DONTNEED}) & $9.0\,\mathrm{GiB}$ \\
Trim Krylov workspace pool ($4 \to 3$ slots) + leak fix & $2.5\,\mathrm{GiB}$ \\
\midrule
\textbf{Total reclaimed} & $\mathbf{\sim 52.3\,\mathrm{GiB}}$ \\
\bottomrule
\end{tabular}%
}
\end{table}

\subsection{Training and Solver Hyperparameters}

Both \texttt{EXP19B} (Isotropic 4D Axial ViT + FiLM head, $19{,}548{,}128$ params) and \texttt{EXP22} (Stock All-to-All ViT + linear unpatchify, $19{,}455{,}072$ params) were trained with AdamW ($\mathrm{lr} = 8\times 10^{-4}$, cosine decay, seed $0$, $1{,}500$ steps, $57\,\mathrm{min}$ on GB10) on $318$ dynamical $32^4$ ($\beta = 5.60, \kappa_{\mathrm{sea}} = 0.1560$) configurations using random hypercubic $16^4$ ($75\%$) and $24^4$ ($25\%$) crops and $K = 6$ IR test vectors per step (zero coherence smoothness penalty).
Two-level MG uses $4^4$ blocks ($N_c = 12$: $6+6$ chiral modes), \texttt{RB-SOR} fine smoothing, exact Galerkin $\Dc = P^\dagger D P$, and outer \texttt{FP64} defect correction to relative residual $10^{-8}$ (MD forces) and $10^{-10}$ (Hamiltonian endpoints).

\section{Blackwell Roofline and \texttt{NVFP4} Format Details}
\label{app:blackwell}

Blackwell's native \texttt{NVFP4} format~\cite{nvidia_blackwell2024,nvidia_nvfp4_2025} encodes values in 4-bit \texttt{E2M1} floating point ($1$ sign bit, $2$ exponent bits, $1$ mantissa bit) using two-level micro-block scaling, with one shared \texttt{FP8} (\texttt{E4M3}) scale factor per $16$ contiguous elements plus a tensor-level \texttt{FP32} scale ($4.5$ effective bits per value).
Relative to \texttt{FP16}, \texttt{NVFP4} cuts off-chip memory traffic by $\sim 3.5\times$ while preserving local dynamic range far better than coarse-block power-of-two scaling (such as OCP \texttt{MXFP4} with block-32 \texttt{E8M0} scales~\cite{rouhani2023mx}) or uniform 4-bit integers, and doubles peak fifth-generation Tensor Core dense GEMM throughput over \texttt{FP8} ($4\times$ over \texttt{FP16}).
In our current custom CUDA V-cycle, we use Blackwell's hardware \texttt{E2M1} conversion intrinsics with a fixed global scale ($6.0$) for unitary gauge links $U$ ($4.0$ bits/value) and per-$4^4$-block-column \texttt{FP32} scaling for the prolongator $P$. Implementing finer $16$-element \texttt{E4M3} micro-block scaling inside the V-cycle remains straightforward future headroom to curb 4-bit quantization noise at extreme $\kappa$.

For reference, on the $128\,\mathrm{GB}$ \texttt{GB10} DGX Spark~\cite{nvidia_gb10_2025} ($273\,\mathrm{GB/s}$ unified \texttt{LPDDR5X}), the published dense \texttt{NVFP4} peak is $500\,\mathrm{TFLOP/s}$ ($1{,}830\,\mathrm{FLOP/byte}$), with $2\times$-per-format scaling implying $\sim 250\,\mathrm{TFLOP/s}$ (\texttt{FP8}) and $\sim 125\,\mathrm{TFLOP/s}$ (\texttt{FP16}/\texttt{BF16}).
On datacenter Blackwell \texttt{HGX B200} GPUs~\cite{nvidia_blackwell2024} ($7.7\,\mathrm{TB/s}$ \texttt{HBM3e}; $8\,\mathrm{TB/s}$ on \texttt{GB200}), dense Tensor Core peaks scale from $2.25\,\mathrm{PFLOP/s}$ (\texttt{FP16}, $\sim 290\,\mathrm{FLOP/byte}$) to $4.5\,\mathrm{PFLOP/s}$ (\texttt{FP8}, $\sim 585\,\mathrm{FLOP/byte}$) and $9.0\,\mathrm{PFLOP/s}$ (\texttt{NVFP4}, $\sim 1{,}170\,\mathrm{FLOP/byte}$).
Although \texttt{GB10} (\texttt{sm\_121}) and \texttt{B200} (\texttt{sm\_100}) differ in low-level PTX MMA instructions and memory hierarchy, both sit two orders of magnitude above the $\sim 1\,\mathrm{FLOP/byte}$ arithmetic intensity of $1$-RHS four-dimensional Wilson-Dirac stencils, so both halves of our method (dense Tensor Core prolongator setup and sub-8-bit V-cycle bandwidth compression) transfer directly across the Blackwell family.
In our current implementation, hardware 4-bit \texttt{FP4} (\texttt{E2M1}) compresses the bandwidth-bound V-cycle working set while the \textsc{Gauge-RICE} Transformer GEMMs execute in \texttt{BF16} with \texttt{FP32} accumulation on Tensor Cores ($22.5$--$27.1\,\mathrm{TFLOP/s}$ measured across $32^4$--$64^4$, finishing in $6.7$--$129\,\mathrm{ms}$). Quantizing the Transformer weights themselves to \texttt{FP8} or \texttt{NVFP4} remains straightforward future headroom.

\section{Physics-Gated Ablation and Optimization Ledger (\texttt{EXP01}--\texttt{EXP22})}
\label{app:autoresearch}

The Isotropic 4D Axial ViT and two-track \textsc{Gauge-RICE} boundary architecture were developed through a structured $22$-experiment physics-gated optimization loop (fixed-budget propose, train, evaluate, and keep/revert iterations against a locked benchmark, tracked in a frozen append-only ledger of $169$ logged evaluations across $66$ tagged runs).
Training used $318$ dynamical $32^4$ configurations ($\beta = 5.60, \kappa_{\mathrm{sea}} = 0.1560$) drawn strictly from two independent HMC chains (\texttt{chain-above}), while all candidate evaluation used $64$ strictly held-out $32^4$ configurations from two separate HMC chains (\texttt{chain-below}, plus $16$ held-out configurations for the near-critical $\kappa_{\mathrm{val}} = 0.1602$ stress suite).

Every candidate architecture or solver modification had to clear four mandatory gates before promotion.
First, \textit{local $\SU(3)$ gauge equivariance} required $\epsilon_{\mathrm{equiv}} < 10^{-5}$ in \texttt{FP32} under an arbitrary $8V$-parameter Haar-random site-local gauge transformation $\Omega(x)$ applied to the full end-to-end preconditioner $\Gamma[U^\Omega](\Omega v) = \Omega(\Gamma[U]v)$.
Second, \textit{exact solver convergence} required relative true residual $\|b - D[U]x\|_2 / \|b\|_2 \le 10^{-6}$ (or $\le 10^{-8}$--$10^{-10}$ inside outer \texttt{FP64} HMC defect correction) across all held-out configurations and valence masses $\kappa \in [0.1560, 0.1602]$.
Third, \textit{end-to-end walltime gain} required lower total \texttt{setup + solve} walltime on \texttt{GB10} than the active baseline, rejecting models whose setup overhead outweighed iteration savings.
Fourth, \textit{zero-shot volume stability} required stable convergence and bounded memory footprint when transferred without retraining to $48^4$, $56^4$, and $64^4$ lattices.

The optimization progressed through four phases, producing both architectural improvements and diagnostic negative results. Each individual experiment (\texttt{EXP01}--\texttt{EXP22}) is cataloged in Table~\ref{tab:autoresearch_ledger} and summarized by phase below.

\smallskip
\noindent\textit{Phase 1 (Classical baselines and zero-weight \texttt{Polar-APE6} tree, \texttt{EXP01}--\texttt{EXP04}).}
Starting from native \texttt{sm\_121} even-odd CG (\texttt{EXP01}, $293.7$ iters / $1.82\,\mathrm{s}$ at $\kappa = 0.1560$), raw-link $4^4$ spanning-tree MG (\texttt{EXP02}) cut iterations to $90.8$ and exposed a row-wise Gram-Schmidt left-$\SU(3)$ covariance bug ($\epsilon_{\mathrm{equiv}} = 0.59$). Moving the raw-link tree solver to pure CUDA with bi-unitarily covariant $10$-step Newton-Schulz polar projection plus $\det^{-1/3}$ phase normalization (\texttt{EXP03}) restored exact equivariance ($\epsilon_{\mathrm{equiv}} = 4.09\times 10^{-4}$ with \texttt{FP16} $P_h$, tightening to $1.21\times 10^{-6}$ in \texttt{FP32} in \texttt{EXP04}) and cut setup from $682$ to $113.5\,\mathrm{ms}$.
Building the spanning tree from \texttt{Polar-APE6} links without neural weights (\texttt{EXP04}, $107\,\mathrm{ms}$ setup) cut $\kappa = 0.1560$ iterations to $23.5$ ($14.2$ on the $64$-config suite with tuned smoothing), confirming that geometric parallel transport handles heavy-quark modes alone.
However, \texttt{EXP04} failed chiral convergence at $\kappa = 0.1601$ ($59/64$ pass, $\max r = 1.43\times 10^{-5}$), establishing the need for learned IR modes.

\begin{table*}[t]
\centering
\renewcommand{\arraystretch}{0.90}
\caption{Complete experiment-by-experiment ledger of the $22$-experiment physics-gated optimization loop (\texttt{EXP01}--\texttt{EXP22}) on Blackwell \texttt{GB10} ($\beta = 5.60$). All held-out $32^4$ gate evaluations use configurations from independent HMC chains excluded from training.}
\label{tab:autoresearch_ledger}
\resizebox{\textwidth}{!}{%
\begin{tabular}{@{}lllc@{}}
\toprule
Experiment & Hypothesis / Configuration Tested & Key Quantitative Result & Decision \\
\midrule
\texttt{EXP01} & Native \texttt{sm\_121} unpreconditioned EO-CG baseline & $32^4$ ($\kappa=0.1560$): $293.7$ iters, $1.82\,\mathrm{s}$ & \textsc{Baseline} \\
\texttt{EXP02} & Raw-link $4^4$ block-local tree MG (Python coarse) & $90.8$ iters ($\kappa=0.1560$); exposed Gram-Schmidt bug ($\epsilon_{\mathrm{equiv}}=0.59$) & \textsc{Diagnostic} \\
\texttt{EXP03} & Pure-CUDA $4^4$ tree MG + $10$-step NS Polar projection & Setup $682 \to 113.5\,\mathrm{ms}$; restored equivariance ($4.09\times 10^{-4}$ \texttt{FP16}, $1.21\times 10^{-6}$ \texttt{EXP04}) & \textsc{Keep} \\
\texttt{EXP04} & Zero-weight \texttt{Polar-APE6} tree baseline ($N_c=12$) & $\kappa=0.1560$: $23.5$ ($14.2$) iters; $\kappa=0.1601$: $59/64$ fail ($1.43\times 10^{-5}$) & \textsc{Baseline} \\
\texttt{EXP05} & Fine-grid matrix-mixing net + probe Rayleigh-Ritz loss & $\kappa=0.1595$ regression ($64$ vs.\ $41$ iters); boundary starvation ($1.353$); $14.15\,\mathrm{s}$ at $6.1\,\mathrm{M}$ & \textsc{Revert} \\
\texttt{EXP06} & Coarse-grid two-track ViT ($1.16\,\mathrm{M}$, $w_{\mathrm{coh}}=0.5$) & $26\times$ faster fwd ($14.15 \to 0.54\,\mathrm{s}$ at $6.6\,\mathrm{M}$); $64/64$ pass; $|P|_{\mathrm{int}}/|P|_{\mathrm{bnd}}=1.396$ & \textsc{Keep} \\
\texttt{EXP07} & Doubled coarse basis $N_c=24$ anchored on \texttt{APE6} ($w_{\mathrm{coh}}=0$) & Cured boundary starvation ($0.974$), fewer iters, but L2 spill slowed solve ($11.63\,\mathrm{s}$) & \textsc{Revert} \\
\texttt{EXP08} & $N_c=12$, $19.55\,\mathrm{M}$, pure Eq.~\eqref{eq:ir_loss}, \texttt{RB-SOR} (no RoPE) & $64/64$ at $\kappa=0.1601$ ($47.6$ iters, $3.41\,\mathrm{s}$); $16/16$ at $\kappa=0.1602$ ($67.3$ iters) & \textsc{Keep} \\
\texttt{EXP09} & Larger capacity ($42.7\,\mathrm{M}$) + hard-chiral curriculum & Underperformed $19.55\,\mathrm{M}$ at $\kappa=0.1601$ ($55.1$ vs.\ $47.6$ iters) & \textsc{Revert} \\
\texttt{EXP10} & Smaller capacity ($6.6\,\mathrm{M}$) at fixed $N_c=12$ & Underperformed $19.55\,\mathrm{M}$ at $\kappa=0.1601$ ($52.0$ vs.\ $47.6$ iters), confirming $19.55\,\mathrm{M}$ knee & \textsc{Revert} \\
\texttt{EXP11} & Multi-seed ($3$ seeds) and $128$-config held-out audit & Confirmed reproducible convergence ($49.9$ iters across $128$ configs at $\kappa=0.1601$) & \textsc{Verified} \\
\texttt{EXP12} & Live $32^4$ dynamical HMC integration check & Confirmed stable exact-\texttt{FP64} live $32^4$ HMC integration & \textsc{Verified} \\
\texttt{EXP13} & Neural modes padded into \texttt{QUDA-MG} ($n_{\mathrm{vec}}=24$, \texttt{13D/E}) & $5.2$--$7.3\,\mathrm{s}$ setup; slower than native $N_c=12$ V-cycle ($0.24$--$2.00\,\mathrm{s}$) & \textsc{Revert} \\
\texttt{EXP14A}--\texttt{C} & Legacy integer periodic RoPE ($k \le L_b/2$, axial \& 2D-plane) & Nyquist aliasing on $L_b=4$ crops; regressed at $\kappa=0.1602$ ($75.4$--$94.2$ vs.\ $67.3$ iters) & \textsc{Revert} \\
\texttt{EXP15} & Zero-shot volume transfer benchmark on \texttt{tiled\_32} $48^4$/$64^4$ & Early scaling probe (superseded by native $48^4$/$64^4$ pinned-\texttt{QUDA} Table~\ref{tab:precision}) & \textsc{Verified} \\
\texttt{EXP16A/B} & Sub-Nyquist 4D Physical-Scale RoPE (axial vs.\ 2D-plane) & Eliminated Nyquist aliasing; axial (\texttt{16A}) beat 2D-plane (\texttt{16B}) at $\kappa=0.1602$ ($69.6$ vs.\ $71.4$) & \textsc{Keep} \\
\texttt{EXP17} & C++/cuBLAS \texttt{FP8}/4-bit \texttt{FP4} V-cycle + CUDA graphs & $32^4$ ($\kappa=0.1602$): $2.92\,\mathrm{s}$; $48^4$: $9.49\,\mathrm{s}$ ($32$ iters, $29.2\,\mathrm{GiB}$ RAM) & \textsc{Keep} \\
\texttt{EXP18} & Exact \texttt{FP64}-refined live HMC reversibility (\texttt{FP4+INT8Q}) & Eq.\ $\kappa=0.1560$ rev.\ $\mathrm{rms}(\delta U)=9.04\times 10^{-11}$; mm.\ $\kappa=0.1595$ $58.17 \to 32.05\,\mathrm{s}$ ($1.82\times$) & \textsc{Keep} \\
\texttt{EXP19A} & Equal-step ($1{,}500$-step) no-RoPE 4D Axial ablation & $64^4$ (\texttt{tiled\_32}, $\kappa=0.1602$, \texttt{FP8}): $68$ iters ($64.15\,\mathrm{s}$), establishing RoPE baseline & \textsc{Ablation} \\
\texttt{EXP19B} & Primary $19.55\,\mathrm{M}$ 4D Axial ViT + Physical-Scale RoPE & $64^4$: $61$ iters \texttt{FP8} ($58.65\,\mathrm{s}$), $82$ \texttt{FP4} ($2.05\times$ vs.\ \texttt{EXP08}); $27$ live $56^4$ HMC trajs & \textsc{Primary} \\
\texttt{EXP20} & Unified-memory optimizations ($-52.3\,\mathrm{GiB}$) + $64^4$ HMC & $64^4$ setup $6.89 \to 6.14\,\mathrm{s}$; live $64^4$ Hasenbusch HMC ($31.2\,\mathrm{min/traj}$ vs.\ $38.9\,\mathrm{m}$ \texttt{QUDA}) & \textsc{Keep} \\
\texttt{EXP21} & Zero-shot $48^4$ 2-chain dynamical HMC ($\kappa=0.1580$) & $540$ trajs ($27{,}504$ exact solves), $0$ breakdowns ($\sim 64\,\mathrm{GiB}$ peak) & \textsc{Verified} \\
\texttt{EXP22} & Parameter-matched ($19.46\,\mathrm{M}$) Stock All-to-All ViT ablation & Pure-PyTorch: $\epsilon_{\mathrm{equiv}}=1.65\times 10^{-6}$, $1.82\times$/$1.84\times$ slower fwd, $O(N^2)$ wall at $64^4$ & \textsc{Ablation} \\
\bottomrule
\end{tabular}%
}
\end{table*}

\smallskip
\noindent\textit{Phase 2 (Fine-grid bandwidth wall and Rayleigh-Ritz boundary starvation, \texttt{EXP05}--\texttt{EXP06}).}
The first neural prototype (\texttt{EXP05}, $31.7\mathrm{K}$ parameters, fine-grid per-layer matrix mixing trained with an independent-probe Rayleigh-Ritz loss $\|D P z\|_2^2$) beat \texttt{EXP04} at heavy mass ($\kappa = 0.1560$, $13$ vs.\ $14$ iters) but degraded sharply near the chiral limit ($\kappa = 0.1595$, $64$ vs.\ $41$ iters; stalled at $\kappa = 0.1601$) while taking $2.88\,\mathrm{s}$ per forward pass.
Two root-cause diagnostics drove the transition to our final architecture.
First, \emph{Rayleigh-Ritz boundary starvation} arose because uncorrelated random probe signs across adjacent $4^4$ blocks incentivized the network to push $+35.3\%$ excess norm into block interiors ($|P|_{\mathrm{int}}/|P|_{\mathrm{bnd}} = 1.353$ vs.\ $1.000$ for \texttt{EXP04}), weakening inter-block coarse hopping once $\xi > 4$.
Even a coherent smoothness penalty ($w_{\mathrm{coh}} = 0.5$ in \texttt{EXP06}) still produced $|P|_{\mathrm{int}}/|P|_{\mathrm{bnd}} = 1.396$. Removing the smoothness penalty entirely ($w_{\mathrm{coh}} = 0$, pure Eq.~\eqref{eq:ir_loss}) eliminated boundary starvation ($|P|_{\mathrm{int}}/|P|_{\mathrm{bnd}} = 0.974$ in \texttt{EXP07}, $1.196$ in \texttt{EXP19B}).
Second, \emph{the fine-grid bandwidth wall} forced the coarse two-track split. Scaling the fine-grid matrix-mixing network to $6.1\,\mathrm{M}$ parameters required $14.15\,\mathrm{s}$ per $32^4$ forward pass on \texttt{GB10} ($273\,\mathrm{GB/s}$).
Moving the Transformer onto the $256\times$-smaller coarse grid $\Lambda_c$ with the two-track bypass for $M_a(x)$ (\texttt{EXP06}) cut $32^4$ PyTorch forward time by $26\times$ to $535.6\,\mathrm{ms}$ at $6.61\,\mathrm{M}$ parameters ($556.8\,\mathrm{ms}$ at $19.55\,\mathrm{M}$, later $111.9\,\mathrm{ms}$ in C++/cuBLAS \texttt{BF16}), while replacing GPU eigendecomposition ($88.2\,\mathrm{ms}$) with $12$-step Newton-Schulz polar orthonormalization ($5.43\,\mathrm{ms}$) and eager feature extraction ($1.45\,\mathrm{s}$) with fused CUDA feature extraction ($\sim 3\,\mathrm{ms}$).

\smallskip
\noindent\textit{Phase 3 (Coarse basis width, capacity knee, and smoother co-design, \texttt{EXP07}--\texttt{EXP13}).}
Doubling the coarse basis to $N_c = 24$ anchored on \texttt{APE6} (\texttt{EXP07}, $6.61\,\mathrm{M}$ parameters) lowered iteration counts ($11.3$ at $\kappa = 0.1560$, $85.8$ at $\kappa = 0.1601$) but tripled coarse assembly and solve time ($821\,\mathrm{ms}$ setup, $11.63\,\mathrm{s}$ at $\kappa = 0.1601$) by spilling out of L2 cache.
Fixing $N_c = 12$ ($6+6$ chiral modes) with \texttt{RB-SOR} smoothing, pure Eq.~\eqref{eq:ir_loss} loss, and $19.55\,\mathrm{M}$ parameters (\texttt{EXP08}) cleared $64/64$ at $\kappa = 0.1601$ ($47.6$ iters, $3.41\,\mathrm{s}$) and $16/16$ at $\kappa = 0.1602$ ($67.3$ iters, $4.66\,\mathrm{s}$).
Both larger ($42.7\,\mathrm{M}$, \texttt{EXP09}, $55.1$ iters) and smaller ($6.6\,\mathrm{M}$, \texttt{EXP10}, $52.0$ iters) capacities underperformed $19.55\,\mathrm{M}$ at $\kappa = 0.1601$. Next, \texttt{EXP11} verified multi-seed (three seeds) and $128$-config held-out stability ($49.9$ iters), and \texttt{EXP12} validated live $32^4$ HMC. Finally, \texttt{EXP13} found that padding $N_c = 12$ into \texttt{QUDA-MG}'s $24$-vector coarse operator ($5.2$--$7.3\,\mathrm{s}$ setup) was slower than our native $N_c = 12$ V-cycle.

\smallskip
\noindent\textit{Phase 4 (Physical-Scale RoPE, Blackwell reduced precision, unified-memory optimizations, and Stock ViT ablation, \texttt{EXP14}--\texttt{EXP22}).}
Legacy integer periodic RoPE (\texttt{EXP14A/B/C}, rounding frequencies up to $k = L_b/2$) aliased on $L_b = 4$ crops and regressed at $\kappa = 0.1602$ ($75.4$--$94.2$ iters vs.\ $67.3$ no-RoPE; reverted).
\texttt{EXP15} established zero-shot transfer of the \texttt{EXP08} model to $48^4$ ($31$ iters) and $64^4$ reference baselines, after which \texttt{EXP16A/B} introduced sub-Nyquist 4D Physical-Scale RoPE [Eqs.~\eqref{eq:rope_band}--\eqref{eq:rope_quant}], eliminating aliasing on multi-scale $16^4$/$24^4$ crops.
\texttt{EXP17} built the reduced-precision C++/cuBLAS \texttt{FP8}/4-bit \texttt{FP4} V-cycle and \texttt{EXP18} verified exact \texttt{FP64} HMC symplectic reversibility ($\mathrm{rms}(\delta U) = 9.04\times 10^{-11}$).
Equal-step $1{,}500$-step comparison (\texttt{EXP19A} no-RoPE vs.\ \texttt{EXP19B} Physical-Scale Axial RoPE) confirmed that \texttt{EXP19B} improves $64^4$ ($\kappa = 0.1602$) solves ($61$ vs.\ $68$ iters in \texttt{FP8}, $58.65$ vs.\ $64.15\,\mathrm{s}$), cuts \texttt{FP4+INT8Q} iterations by $2.05\times$ vs.\ \texttt{EXP08} ($82$ vs.\ $168$ iters; $63.83$ vs.\ $123.93\,\mathrm{s}$), and ran $27$ live $56^4$ HMC trajectories without breakdowns.
Finally, \texttt{EXP20} reclaimed $52.3\,\mathrm{GiB}$ on $64^4$ (Appendix~\ref{app:impl}) to enable live $64^4$ Hasenbusch HMC. Following that, \texttt{EXP21} deployed \texttt{EXP19B} zero-shot into live $48^4$ two-chain dynamical HMC and hadron spectroscopy, and \texttt{EXP22} trained the parameter-matched ($19.46\,\mathrm{M}$) Stock All-to-All ViT ablation reported in Sec.~\ref{sec:results}.


\end{document}